%% file: main.tex
\documentclass[letterpaper,twocolumn,10pt]{article}
\usepackage{usenix2020}

\usepackage{amsmath}
\usepackage{graphicx}
\usepackage{subcaption}
\usepackage{tikz}
\usepackage{xcolor}
\usepackage{xspace}
\usepackage{cleveref}
\usepackage{booktabs}
\usepackage{longtable}
\usepackage{fancyvrb}
\usepackage{upquote}
\usepackage{array}
\usepackage{ragged2e}

\usetikzlibrary{arrows}
\usetikzlibrary{arrows.meta}
\usetikzlibrary{calc}
\usepackage{float}
\usepackage{url}
\usepackage{hyperref}

\usepackage{enumitem}
\usepackage{tabularx}
\usepackage[moderate,leading=normal,margins=normal,sections=tight,lists=normal,bibnotes=normal]{savetrees}
\setlist{nosep,leftmargin=*}

\usetikzlibrary{arrows.meta,calc}

\newcommand{\Framework}[0]{zapOS\xspace}
\newcommand{\ourlinux}[0]{zapux\xspace}
\newcommand{\ourasterinas}[0]{zaperinas\xspace}

\makeatletter
\newcommand{\mypar}[1]{\if@nobreak\else\vspace{1ex}\fi\noindent\textbf{\textit{#1}}}
\makeatother

\begin{document}

\date{}
\title{\Large \bf \Framework: A Framework for OS Evolution}

\author{
  Aneesh Durg$^{1}$, Yingqi Cao$^{1}$, Arthur Peters$^{1}$, Sujay Yadalam$^{1}$,\\
  Aanya Singh$^{1}$, Aditya Atul Tewari$^{1}$, Gaurav Vipat$^{1}$, Emmett Witchel$^{1}$,\\
  Michael Swift$^{2}$, Aditya Akella$^{1}$, Christopher J. Rossbach$^{1}$\\[0.6em]
  $^{1}$University of Texas at Austin \qquad $^{2}$University of Wisconsin--Madison
}

\maketitle

\input{src/abstract}
\input{src/intro-v2-evolution}
\input{src/background-v2}

\input{src/design_new}
\input{src/impl}
\input{src/evaluation}
\input{src/related-tight}

\input{src/conclusion}

\newpage
\bibliographystyle{plain}
\bibliography{bibliography}

\appendix
\onecolumn
\begingroup
\let\origunderscore\_
\newcommand{\breakableunderscores}{\renewcommand{\_}{\origunderscore\allowbreak}}
\newcolumntype{L}[1]{>{\RaggedRight\arraybackslash}p{#1}}
\newcolumntype{Y}{>{\RaggedRight\arraybackslash}X}
\setlength{\LTcapwidth}{\textwidth}
\setlength{\parindent}{0pt}
\setlength{\parskip}{0.5\baselineskip}
\input{src/appendix}
\endgroup
\end{document}

%% file: src/abstract.tex
\begin{abstract}
Prior work has shown that OS resource-management policies
specialized to an application, hardware, and environment
can substantially outperform general-purpose policies.
Production kernels contain hundreds of such policies,
offering a vast space of potential specializations.
LLM agents can generate, evaluate, and refine these
specializations far faster than human experts, a process
we call \emph{policy search}.
However, existing kernels offer limited support for such search.
Many policies lack runtime configuration interfaces or
are embedded in the mechanisms they control, and existing
extension frameworks such as eBPF were not designed to
support policy search.

We present \Framework{}, an OS design pattern for
agent-driven policy search and runtime policy evolution.
\Framework{} supports \emph{observation} of kernel state
across subsystems, \emph{adaptation} of OS behavior at
runtime, and \emph{recovery} of kernel state upon policy
revocation.
\Framework{} exploits function boundaries to expose
kernel events and state through Observable Queues
(\emph{OQueues}) and lets agents replace decision logic
with verified eBPF programs or trusted kernel modules
through \emph{replaceable functions}.
Developer annotations and static analysis identify
which functions eBPF policies may replace and what
kernel state must be preserved or rebuilt upon revocation.
We implement \Framework{} in Linux and Asterinas,
a Rust-based kernel.
OQueues and replaceable functions add tens of nanoseconds
per call, with no overhead for unobserved functions.
Using \Framework{}, an agent improves RocksDB throughput
by up to 3.1$\times$ on Linux, and reduces SQLite p99 latency by 27\%
on Asterinas.

\end{abstract}

%% file: src/intro-v2-evolution.tex
\section{Introduction}
\label{sec:introduction}

Operating systems manage resources through policies that decide, for example, which task runs next, which pages are reclaimed, and how far ahead a file is read.
Default policies are designed to perform acceptably across a wide range of workloads and hardware, yet no default is best for all settings~\cite{exokernel,spin,ghost,sched-ext,cache-ext,pageflex,fault-bpf}.
Prior work has shown substantial gains from specializing individual policies, such as page-cache eviction, to an application~\cite{cache-ext}, and even from jointly tuning existing parameters across several kernel subsystems~\cite{tuxbot}.

The appropriate specialization often becomes apparent only after deployment, and can change over time.
Consider a database serving predominantly point lookups.
Prefetching adjacent pages may waste I/O bandwidth, as the application is unlikely to access them.
If the workload changes and range scans come to dominate the workload, however, prefetching can substantially improve throughput.
Realizing these gains may also require changing the eviction policy to retain prefetched pages until they are accessed and the I/O scheduler to prevent prefetch requests from delaying more urgent reads.

Even for this one application, the best combination of policies depends on the query mix, available memory, storage hardware,
and contention from other applications.
Anticipating these conditions across all deployments of a general-purpose OS and developing policies effective for each is impractical.
Instead, we could develop specialized policies as the need for them arises, guided by observations of the running system.  As conditions change, we could revisit the specializations, refine the algorithms, or develop new ones.

\emph{We envision a future in which an OS can continually evolve to meet the performance objectives of the applications it runs.}
Such evolution entails developing, evaluating, and replacing resource-management policies and their supporting mechanisms over the lifetime of a deployment, without interrupting the applications it serves.
Two deployments of the same OS could thus use substantially different algorithms, each tailored to its applications and hardware.
In this paper, we take a step toward this vision with \textit{\Framework{}}, which provides the OS infrastructure for runtime policy evolution.

Two opportunities make this vision practical to pursue.
First, decades of OS development have given us hundreds of points at which we can influence how the kernel manages resources.
A recent study of Linux identifies more than 330 performance policies across CPU scheduling, memory management, block I/O,
file systems, and power management~\cite{qin-policies}.
These include choices about cache sizes, limits, scan lengths, and when to flush, merge, compact, or reclaim.
Together, these decisions constitute a vast optimization surface already present in the kernel. We can specialize an OS for an
application by changing how it makes many of these decisions in concert, even when changing any one of them has little effect.

Second, advances in AI coding and reasoning make it increasingly feasible to explore this space systematically.
Historically, specializing even one policy has required substantial effort from researchers and kernel developers~\cite{sched-ext,cache-ext}.
Today, an LLM agent can read kernel source and traces, hypothesize what limits application performance, generate one or more policies, and use their measured effect on the application to refine them.
We call this process \emph{policy search}: an agent can explore which kernel decisions to change, which signals to collect across subsystems, what state to maintain, and which algorithms to implement.
Recent work shows that such search produces effective policies~\cite{vulcan,barbarians,heuristics-dead,glia,sched-agent}.
In our experiments, an agent can generate, deploy, and evaluate several candidate policies per hour.

As the cost of generating policies falls, the scope of OS evolution increasingly depends on what kernel behavior new
policies can observe and what decisions they can change. Supporting such evolution raises two fundamental challenges.

\emph{First, the kernel interfaces needed to implement a new policy may only become apparent during search.} 
Consider readahead again.
Linux readahead recognizes only sequential reads, so an agent may want to detect other access patterns, such as strided reads, and prefetch the pages that such a reader will use.
It may also want to size each prefetch using signals that readahead does not see today: how often the reader is scheduled and how long its reads take to complete together tell the policy how many pages the reader will consume while a read is in flight.
Linux exposes only a tunable limit on the readahead window, and no existing eBPF framework lets a policy choose \textit{which} pages to prefetch.
Such needs are common (\S\ref{sec:background}). 
Requiring developers to build new
interfaces or eBPF frameworks for each such opportunity would severely limit
the scope and pace of policy search.

\emph{Second, the OS must support replacing policies with 
substantially different implementations while applications
continue to run.} A new eviction 
policy must account for pages already in
memory, and the kernel must coordinate the transition across
the functions that track accesses, insert pages, and select
eviction candidates.
Further, the decisions of an agent-generated policy can
have consequences well beyond application performance.
Even a policy that executes safely can violate kernel
invariants or prevent applications from making
progress~\cite{heuristics-dead,simplebpf,sched-agent}.
The kernel must be able to constrain the actions of such
policies and revoke them.

\Framework{} builds on two design insights.
First, function boundaries throughout the kernel provide
a common basis for observing OS behavior and replacing
decisions. An agent can choose observation and decision
points independently and propose additional ones as it
discovers what a new policy requires.
Second, many resource-management decisions can be separated
from the kernel operations that maintain the state needed
to resume the default policy.
For example, an eviction policy can rank pages using its
own queues while the kernel tracks resident pages.
If the policy is revoked, the kernel can still identify
eviction candidates without its cooperation.

\Framework{} provides two complementary abstractions.
\emph{OQueues}~\cite{oqueue} expose function calls, arguments,
and return values to multiple observers. An agent can examine
these events during search and generate code that derives new
signals from them as the policy runs.
\emph{Replaceable functions} let an agent replace kernel
decision logic at runtime with eBPF programs and combine
these replacements with observers across subsystems to
form a policy.
The kernel installs and removes these components together.
An agent can propose additional instrumentation, mark
functions as replaceable, or extract inline decisions
into replaceable functions. Once reviewed by a developer,
these changes can be reused across candidate policies.

To support \emph{recovery} upon revocation, developers
annotate kernel state to indicate what must be preserved,
reconstructed, or discarded.
\Framework{} statically rules out eBPF replacements for
functions that can directly or indirectly modify state
that must be preserved.
At runtime, a \emph{guard} attached to a replaceable function
enforces the constraints every replacement must satisfy,
such as a readahead window no larger than the device allows.
An agent proposes each new decision point and its guard
for developer review. Once approved, the guard applies to
all subsequent replacements without further review.
Upon a guard violation, the kernel revokes the policy, restores
the default implementations, and rebuilds or discards
affected state according to the annotations.
We discuss our safety guarantees and 
limitations in \S\ref{sec:background:safety}.

We implement \Framework{} in two existing OSes,
Linux~7.0 (\ourlinux{}) and Asterinas~\cite{asterinas} (\ourasterinas{}), a Rust-based kernel.
Of the policies identified in a recent study of Linux~\cite{qin-policies}, \ourlinux{} makes all 343 replaceable at runtime.
For each new policy, enabling replacement changed at most 85 lines (median 14) and in total the trusted boundary required reviewing 2,082 changed lines (1,744 added, 338 removed) (\S\ref{sec:eval:coverage}).

Using \Framework{}, an agent jointly specialized multiple
policies to improve throughput on a RocksDB YCSB-F workload
by 3.1$\times$ (\S\ref{sec:eval:ycsb-search}).
\Framework{} enabled the agent to specialize policies
that Linux does not expose for configuration and to
coordinate decisions across subsystems.
For example, on YCSB-E, the agent improved throughput by 1.36$\times$
by trimming prefetch hints based on block-layer completions
and adjusting the free-memory reserve.
RocksDB continued serving requests throughout policy
changes, with a median of 0.7~s to unload one policy set
and 1.3~s to load the next (\S\ref{sec:eval:ycsb-search}).
On \ourasterinas{}, an agent reduced SQLite p99 latency by 27\% (\S\ref{sec:eval:asterinas}).

%% file: src/background-v2.tex
\section{What Does OS Evolution Require?}
\label{sec:background}

This section identifies what an OS must provide to support policy evolution.
We first study two decades of OS policy improvements and find that most needed more than a new algorithm for an existing decision: they also needed new signals, new mechanisms, or changes in several places at once.

\subsection{Sources of policy improvement}

\begin{figure}[t]
  \centering
  \setlength{\belowcaptionskip}{-10pt}
  \begin{subfigure}{0.9\columnwidth}
    \centering
    \input{diagrams/sources-dominant}
    \caption{Dominant source of policy improvement.}
    \label{fig:policy-gains-causes}
  \end{subfigure}
  \par\vspace{3ex}
  \begin{subfigure}{0.9\columnwidth}
    \centering
    \input{diagrams/sources-combined}
    \caption{Number of sources each enhancement combines.}
    \label{fig:sources-combined}
  \end{subfigure}
  \caption{Sources of gain in 306 OS policy enhancements.}
  \label{fig:sources}
\end{figure}
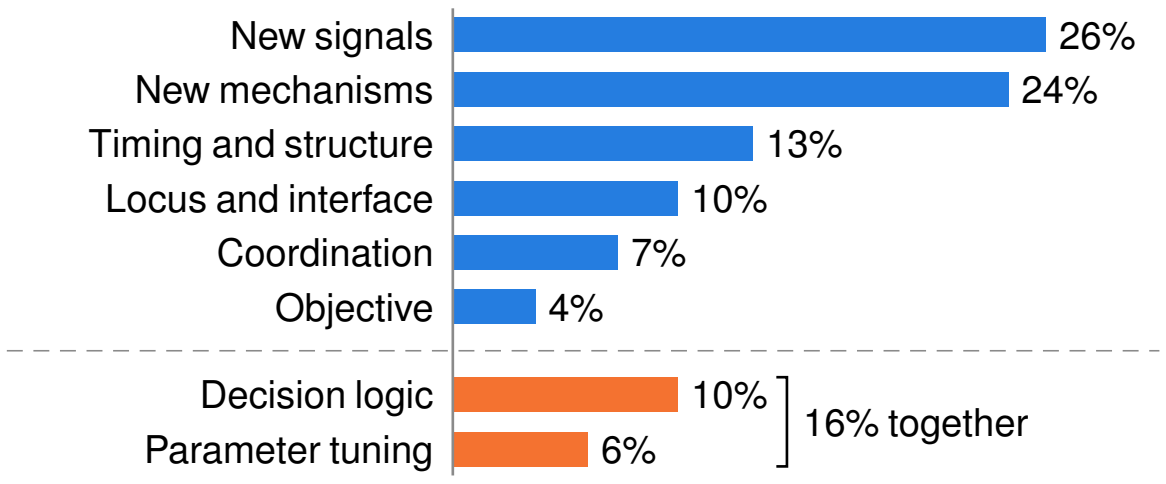
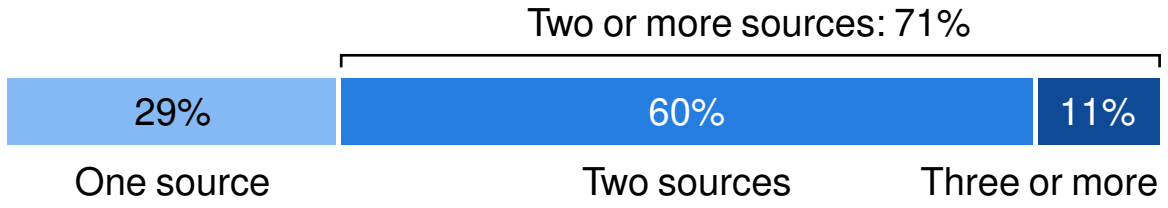

We examined 306 OS policy enhancements from 179 published
papers and 127 changes merged into upstream Linux over
the past two decades, spanning CPU scheduling, memory
management, storage, networking, and power management.
For each enhancement, we identified the dominant and
contributing sources of improvement.
Figure~\ref{fig:sources} shows how often each source dominated.

\mypar{Decision logic and parameters are rarely enough.}
Although most extensibility frameworks (e.g. eBPF frameworks) focus on these
two aspects, they were the dominant source of improvement
in only 16\% of the enhancements
(Figure~\ref{fig:policy-gains-causes}).
Only 6\% of all enhancements relied on them alone.

\mypar{New signals and mechanisms dominate.}
New signals accounted for the largest gains in 26\% of
enhancements. Applications with similar page fault rates,
for example, may spend very different amounts of time
waiting for memory. TMO~\cite{tmo} uses this stall time, instead of fault count, to estimate the cost of reclaiming memory from an
application. Similarly, PACT~\cite{pact} uses LLC miss
stalls instead of access counts to identify pages that
would benefit most from faster memory.

In another 24\% of enhancements, the largest gains came
from new mechanisms or data structures.
A mechanism can make an action cheap enough for a policy
to use frequently. For example, Shinjuku~\cite{shinjuku}
reduces the cost of preemption, making it practical to
preempt long-running requests every few microseconds
to improve latency for short requests.

\mypar{Most enhancements combine several changes.}
In 71\% of the enhancements, two or more sources contributed to the gains (Figure~\ref{fig:sources-combined}). 
Consider Linux's move from two-list LRU to multi-generational LRU (MGLRU)~\cite{mglru}. This combined three changes: grouping pages into
multiple generations, scanning page tables to identify recently accessed pages, and using refaults of recently evicted pages to decide which pages to protect.

Some enhancements (e.g., Shinjuku~\cite{shinjuku}) require fundamentally new kernel mechanisms.
Others can substantially change how the OS manages
resources while retaining the mechanisms already in place.
We explore how far we can evolve an existing OS via the latter approach by
combining information from across the kernel with new
decision algorithms and supporting data structures.

\subsection{What must a policy be able to change?}

Consider Linux's readahead policy, which detects sequential reads and prefetches a window of pages ahead of the reader~\cite{wu-readahead}.
It recognizes only sequential access, so a reader that moves through a file at a fixed \emph{stride} is treated as random and gets little prefetching.
It also sizes the window without regard to how quickly a reader consumes pages, so the same window may stall one reader and waste memory and I/O on another.

We use an agent to evolve this policy to detect strided readers and to prefetch the pages each reader will consume while a read completes.
This involved three kinds of changes.

\textbf{New signals.}
The new policy combines a reader's progress through a file with its scheduling history and disk I/O latency to estimate how many pages the reader will consume while a read completes.
It also monitors reclaim activity to limit prefetching under memory pressure.

\textbf{New triggers.}
It collects this information before the kernel decides what to prefetch.
It therefore runs code at context switches and I/O completions, periodically assesses reclaim activity, and maintains its estimates across these events.

\textbf{Changes to multiple decisions.}
Linux classifies the access pattern and chooses the pages to prefetch inline, inside \texttt{page\_cache\_sync\_ra()}, so neither is a decision that an agent can replace directly.
Further, the new policy requires changing both: an access-pattern detector and a prefetch-page selector.
The two must agree on what a detected pattern means, so the policy replaces them together.

\emph{Even if we could replace every decision in the
kernel, we would still need a way to collect and
process information elsewhere in the kernel, often
well before a decision is made.}
An OS should therefore let agents freely combine
observations and decisions across subsystems.
Since the needs of new algorithms are difficult to
anticipate, exposing additional observations and
decisions should be inexpensive.

\subsection{What must survive a change of policy?}

The readahead policy above maintains state across observations and uses it to make two related decisions.
Introducing such a policy into a running kernel raises three issues.

\textbf{Warm-up.}
When the new policy takes over, applications may already be partway through reading their files.
The kernel knows their current readahead windows, but the new policy has not seen the requests needed to recognize each reader's access pattern, and it lacks the scheduling and I/O history needed to estimate how quickly each reader will consume prefetched pages.

\textbf{Coordinated replacement.}
The new policy both detects a reader's access pattern and chooses the pages to prefetch.
Switching these decisions independently could leave Linux's page selection acting on a strided pattern it does not understand.
More generally, components of a policy may depend on a common interpretation of shared state and must change together.

\textbf{Revocation.}
Suppose the kernel must revoke the new policy without its cooperation.
It can discard the policy's detected patterns and estimates, perhaps at a temporary cost in performance.
However, some reads may still be in flight, with applications waiting for them to complete.
The kernel must retain the information needed to complete these requests.

\emph{We must therefore distinguish state a policy uses to make good decisions from state the kernel needs to continue operating.}
Both can reside in the same data structure: a cached page, for example, can carry both a readahead marker and an indication of whether its I/O has completed.
Losing the marker may hurt performance, while losing the completion status can stall an application indefinitely.

Separating these two kinds of state also reduces developer effort.
If the policy only names the pages to prefetch and the kernel remains responsible for issuing and completing the reads, developers need not revisit how each new prefetching algorithm handles outstanding I/O.

%% file: diagrams/sources-dominant.tex
\begin{tikzpicture}[font=\footnotesize\sffamily,
    every node/.style={text height=1.45ex, text depth=0.3ex}]
  \definecolor{srcNew}{HTML}{257DE0}
  \definecolor{srcAlg}{HTML}{F47230}
  \definecolor{srcRule}{HTML}{8A8A8A}
  \pgfmathsetmacro{\cw}{\linewidth/28.45274}
  \def\lw{2.95}
  \def\bh{0.23}
  \def\pitch{0.36}
  \def\gap{0.22}
  \pgfmathsetmacro{\u}{(\cw-\lw-0.75)/79}

  \newcommand{\srcbar}[4]{%
    \pgfmathsetmacro{\len}{#3*\u}%
    \pgfmathtruncatemacro{\pct}{round(#3/306*100)}%
    \fill[#4] (\lw, #1-\bh/2) rectangle (\lw+\len, #1+\bh/2);
    \node[anchor=east, inner sep=0pt] at (\lw-0.12, #1) {#2};
    \node[anchor=west, inner sep=0pt] at (\lw+\len+0.08, #1) {\pct\%};
  }

  \foreach \name/\count [count=\i from 0] in {
      New signals/79, New mechanisms/74, Timing and structure/40,
      Locus and interface/30, Coordination/22, Objective/11} {
    \srcbar{-\i*\pitch}{\name}{\count}{srcNew}
  }
  \pgfmathsetmacro{\ya}{-6*\pitch-\gap}
  \pgfmathsetmacro{\yb}{-7*\pitch-\gap}
  \srcbar{\ya}{Decision logic}{30}{srcAlg}
  \srcbar{\yb}{Parameter tuning}{18}{srcAlg}

  \draw[srcRule, line width=0.5pt] (\lw, \bh/2+0.06) -- (\lw, \yb-\bh/2-0.06);
  \pgfmathsetmacro{\ys}{-5.5*\pitch-\gap/2}
  \draw[srcRule, line width=0.3pt, densely dashed] (0, \ys) -- (\cw, \ys);

  \pgfmathsetmacro{\xb}{\lw+30*\u+0.72}
  \pgfmathtruncatemacro{\both}{round((30+18)/306*100)}
  \draw[line width=0.5pt] (\xb-0.07, \ya+\bh/2) -- (\xb, \ya+\bh/2)
    -- (\xb, \yb-\bh/2) -- (\xb-0.07, \yb-\bh/2);
  \node[anchor=west, inner sep=0pt] at (\xb+0.1, {(\ya+\yb)/2}) {\both\% together};
\end{tikzpicture}

%% file: diagrams/sources-combined.tex
\begin{tikzpicture}[font=\footnotesize\sffamily,
    every node/.style={text height=1.45ex, text depth=0.3ex}]
  \definecolor{srcOne}{HTML}{84B9F3}
  \definecolor{srcTwo}{HTML}{257DE0}
  \definecolor{srcMany}{HTML}{0F4A96}
  \pgfmathsetmacro{\cw}{\linewidth/28.45274}
  \def\bh{0.44}
  \def\sep{0.018}
  \pgfmathsetmacro{\xa}{88/306*\cw}
  \pgfmathsetmacro{\xb}{(88+185)/306*\cw}
  \pgfmathtruncatemacro{\pone}{round(88/306*100)}
  \pgfmathtruncatemacro{\ptwo}{round(185/306*100)}
  \pgfmathtruncatemacro{\pmany}{round(33/306*100)}
  \pgfmathtruncatemacro{\pmulti}{round((185+33)/306*100)}

  \fill[srcOne]  (0, 0) rectangle (\xa-\sep, \bh);
  \fill[srcTwo]  (\xa+\sep, 0) rectangle (\xb-\sep, \bh);
  \fill[srcMany] (\xb+\sep, 0) rectangle (\cw, \bh);

  \node[inner sep=0pt] at ({\xa/2}, \bh/2) {\pone\%};
  \node[inner sep=0pt, text=white] at ({(\xa+\xb)/2}, \bh/2) {\ptwo\%};
  \node[inner sep=0pt, text=white] at ({(\xb+\cw)/2}, \bh/2) {\pmany\%};

  \node[anchor=north, inner sep=0pt] at ({\xa/2}, -0.1) {One source};
  \node[anchor=north, inner sep=0pt] at ({(\xa+\xb)/2}, -0.1) {Two sources};
  \node[anchor=north east, inner sep=0pt] at (\cw, -0.1) {Three or more};

  \draw[line width=0.5pt] (\xa+\sep, \bh+0.07) -- (\xa+\sep, \bh+0.15)
    -- (\cw, \bh+0.15) -- (\cw, \bh+0.07);
  \node[anchor=south, inner sep=0pt] at ({(\xa+\cw)/2}, \bh+0.22)
    {Two or more sources: \pmulti\%};
\end{tikzpicture}

%% file: src/design_new.tex
\input{src/sect3-revised}

\section{Live Policy Replacement and Recovery}
\label{sec:live}

\Framework must manage the policy lifecycle: how an agent proposes the replacement of an existing policy, how it becomes active as a unit, and how it is detached.

\Framework{} divides agent-generated code into two tiers.
The first comprises eBPF policies on both Linux and
Asterinas (\S\ref{sec:implementation}).
eBPF confines a policy's writes to its own state,
allowing it to affect kernel state only through returned
decisions, rewritten arguments, and calls to \texttt{kfuncs}.
Guards and the state restrictions described below bound
these effects, allowing agents to load, replace, and
remove policies at runtime without further review.
The second comprises native code, including modules,
livepatches that expose or refactor sites, \texttt{kfuncs},
rebuild functions, and guards. Such code can write
arbitrary kernel memory, and neither guards nor recovery
can reliably detect or repair erroneous writes.
The replaceable functions and \texttt{kfuncs} available
to a policy thus form a developer-reviewed
\emph{trusted boundary}, which is typically small
(\S\ref{sec:eval:coverage}).
An agent may also develop and test native code, such as
a module implementing a new mechanism, in a guest
dedicated to policy search.

\subsection{Switching a Policy Under Load}
\label{sec:design:lifecycle}

A policy has three phases: WARMUP, ACTIVE, and DETACH.
In the WARMUP phase, it observes the current policy's decisions and state and prepares to take control.
It can attach observers, but not replacers.
For example, an attached new page reclamation policy may count accesses and track which queue each folio is in while the default policy makes decisions, so that the new policy adopts with warm state.
When the policy transitions to the ACTIVE phase, the policy starts making the decisions.
A policy must call \texttt{propose\_ready} to inform \Framework that it is ready to become ACTIVE.
When a replacer from a policy is attached to a function, \Framework places the call behind a branch reading a policy-specific variable initialized to false.
To make a policy active, \Framework performs a single atomic store to the variable.
The kernel makes the update once the new policy has proposed it and no CPU is currently inside a call to the old policy that began before the commit.
This mechanism is similar to RCU.
Guards on the functions the new policy replaces are already installed (\S\ref{sec:design:guards}), so its first decision is checked like every later one.
If the CPUs are not ready within 100~ms, the commit aborts and the new policy does not become active.
The old policy is not completely released until all in-flight calls to the policy complete, upon which the state of the policy is destroyed.
In the DETACH phase the policy yields to the default policy; this is triggered by attaching another policy, a guard detecting a violation, or an administrator explicitly uninstalling the policy.
A detaching policy must acknowledge within the same timeout; if it does not, or if a guard triggers, it is revoked using the process we describe in \S\ref{sec:design:guards}.

\subsection{State Management}
\label{sec:design:state}
\label{sec:design:recovery}

Agent-written policies may contain bugs or violate kernel invariants~\cite{sched-agent, simplebpf, heuristics-dead}, so a guard or an administrator must be able to remove a policy at any time, without its cooperation.
After a revocation, the default policy must be able to resume using only state the kernel can trust.
\Framework ensures this by limiting the kernel state a policy can write.
A developer tags each kernel data structure with a class that determines how its contents are restored after a revocation, and \Framework uses the tags to decide which functions an eBPF policy may replace: a policy may not replace a function which writes state the kernel must preserve, directly or indirectly.
This rule by itself would exclude policies that only need to influence such a write, for example by choosing where an element is inserted.
For these functions \Framework provides a narrower form of replacement, the \emph{argument rewriter}, which changes the arguments a function receives but always runs the function's original body.

\mypar{Interacting with kernel state.}
There are three classes of writing functions:
(1) A \emph{protected} structure is written only by code that has not been replaced.
A function cannot be replaced if it writes a protected structure, or if it calls, directly or indirectly, a function that does. For example, a policy cannot replace \texttt{enqueue\_task}
because it writes to the scheduler's protected run queue
After a revocation, a protected structure therefore holds what the kernel's own code wrote and needs no repair. 
(2) A \emph{reconstructible} structure may be written by a policy's replacements, because the kernel can rebuild it from state it can trust.
Linux's slab partial lists are an example: a slab's membership follows from its own object counts, which only trusted code writes.
After a revocation the kernel calls a developer-supplied function to rebuild each such structure.
(3)  \emph{Caches} are dropped and refilled on demand, since losing them costs performance only. The page cache's shadow entries are an example: they record when a page was evicted so that reclaim can recognize a refault, and without them reclaim is only less accurate.
\S\ref{sec:impl:phos} describes how we classified Linux's data structures.

To avoid limiting the possible policies,
\Framework separates the decision about a write from the write itself: a replaceable function returns the decision, and default code that no policy can replace performs the write.
For example, when a folio is added to an LRU list, a replaceable function chooses whether it goes to the head or the tail, and \texttt{lru\_add} performs the insertion.
A policy can therefore change where the folio is placed but cannot prevent its insertion.

Some writes to protected structures are not easily separated from the decision: the policy needs to change the inputs of the function that performs the write.
A developer annotates such a function as \emph{arg-rewritable}.
A policy may then attach an \emph{argument rewriter}, to run the original function with modified arguments.
The write is still performed by the original function and cannot be suppressed, and a guard can bound the rewritten arguments (\S\ref{sec:design:guards}).
For example, ext4's block allocator writes protected state and cannot be replaced, but the function that computes its goal block is arg-rewritable, so a policy can steer where a file's blocks are placed.

For a structure that keeps its elements in order, a second tag determines how that order is restored.
\texttt{FREE} means default code does not depend on the order (e.g. page allocator free lists), so a policy may reorder the structure freely.
\texttt{DERIVED} means default code depends on the order but the kernel can recompute it from state it trusts, as the order of an LRU list follows from per-folio fields: a policy may reorder the structure, and a developer-supplied callback re-sorts it when the default implementation resumes.
\texttt{SEMANTICORDER} means the order is part of the structure's contents and cannot be recomputed, as in a pipe or a queue of unflushed writes, so a policy may not reorder it.

\mypar{Policy-private state.}
A new policy may keep state of its own (e.g., readahead's per-reader estimates), in eBPF maps,
but cannot remove state from a kernel structure.
Default code never reads this state, so the kernel discards it on policy removal.

\subsection{Guarding and Revoking Policies}
\label{sec:design:guards}

A \emph{guard} is trusted code that checks what a policy does at one interposition point.
The guard of a replaceable function inspects each decision that a replacement returns, and the guard of an arg-rewritable function compares the arguments before and after the rewriter.
For example, a guard on \texttt{get\_next\_ra\_size} can reject a window larger than the device's maximum.
When a guard rejects a decision, \Framework revokes the whole policy.

A guard specifies what the kernel requires of any replacement of a function.
There is only one guard per replaceable function, and it is written when the function is exposed.
When an agent proposes to make a function replaceable or arg-rewritable, or to extract a decision into a new function (\S\ref{sec:design}), it proposes a guard along with the annotation, and a developer reviews the two together.
An eBPF candidate that uses only existing replaceables runs without review, so the developer enters the loop only when the set of replaceables grows.
Replaceables are added far less often than candidates are proposed.
In the five application searches of \S\ref{sec:eval:novel}, each up to four hours long, the agent marked five new replaceable functions, while a search evaluates several candidates per hour.
A guard is installed before any policy can replace its function, so no policy makes a decision over guarded code unchecked.
Guards are native code, so they are part of the trusted code (\S\ref{sec:live}).

\subsection{Revoking Policies and Recovering Kernel State}

\Framework revokes a policy when a guard rejects one of its decisions, when an administrator removes it, or when it fails to acknowledge a detach request in time (\S\ref{sec:design:lifecycle}).
Revocation does not require the policy's cooperation: the kernel returns every function the policy replaced to its default implementation, removes the policy's rewriters and observers, and waits for calls already running in policy code to return.
Until revocation completes, a new policy cannot replace any functions replaced by the old policy.

\mypar{Recovery.}
After a revocation, the kernel restores each structure the policy could have written, based on its tag.
It rebuilds each reconstructible structure, re-sorts each \texttt{DERIVED} structure, and drops the contents of each cache; protected structures need no action.
The structures a policy could have written are those that the functions it replaced, or whose arguments it rewrote, can write, as well as the structures written by the \texttt{kfuncs} it calls.
Recovery briefly delays applications that use these structures (\S\ref{sec:eval:recovery:replay}). Limiting the rate at which policies are proposed bounds its total cost.

\mypar{Recovery limitations.}
\Framework guarantees only that protected structures are written by default code.
Recovery of reconstructible structures and of derived order depends on tags and rebuild functions that a developer reviews but \Framework does not verify: a wrong tag or a faulty rebuild function can leave state inconsistent after a revocation.
Recovery also does not undo decisions that took effect while the policy ran, such as pages it chose to evict.
Formal verification of tags, rebuild functions, and policies~\cite{sel4, vep, rex} could close these gaps.

\subsection{Safety Guarantees and Limitations}
\label{sec:background:safety}

For eBPF policies, \Framework{} provides the execution
safety afforded by the verifier, restricts which kernel
state a policy can modify, and enforces developer-specified
constraints at guarded decision points
(\S\ref{sec:live}). Policies implemented as native kernel
modules are trusted code.

The protection a guard provides depends on the constraints
it checks. For example, an allocation policy could select
an already allocated page without making an illegal
memory access. A guard that checks whether the selected
page is free can prevent such a decision.
Guards can also enforce constraints across decisions.
For example, a guard could detect when a runnable task
has waited longer than a specified bound, much like the
watchdog in \texttt{sched\_ext}~\cite{sched-ext}.

\Framework{} does not guarantee that the constraints
enforced at individual decision points collectively
preserve kernel and application correctness or liveness.
Providing stronger guarantees while retaining the
flexibility to explore a broad range of policies
remains an open problem.

%% file: src/sect3-revised.tex
\section{Designing for Runtime Policy Evolution}
\label{sec:design}

As \S\ref{sec:background} showed, a new policy may
require new signals, run code at different points
in the kernel, and change several decisions together.
These needs may emerge only during policy search.
Existing extension frameworks expose predefined hooks
in a subsystem~\cite{sched-ext,cache-ext,fetchbpf}.
Supporting a decision outside these hooks requires
extending the framework or building a new one.

\begin{figure}[t]
  \centering
  \resizebox{\columnwidth}{!}{%
    \input{diagrams/lifecycle-revised2.tex}%
  }
  \caption{A readahead policy in \Framework{}. \Framework{} allows 3 functions to be replaceable.
  The kernel switches all of them together.}
  \label{fig:design:lifecycle}
\end{figure}
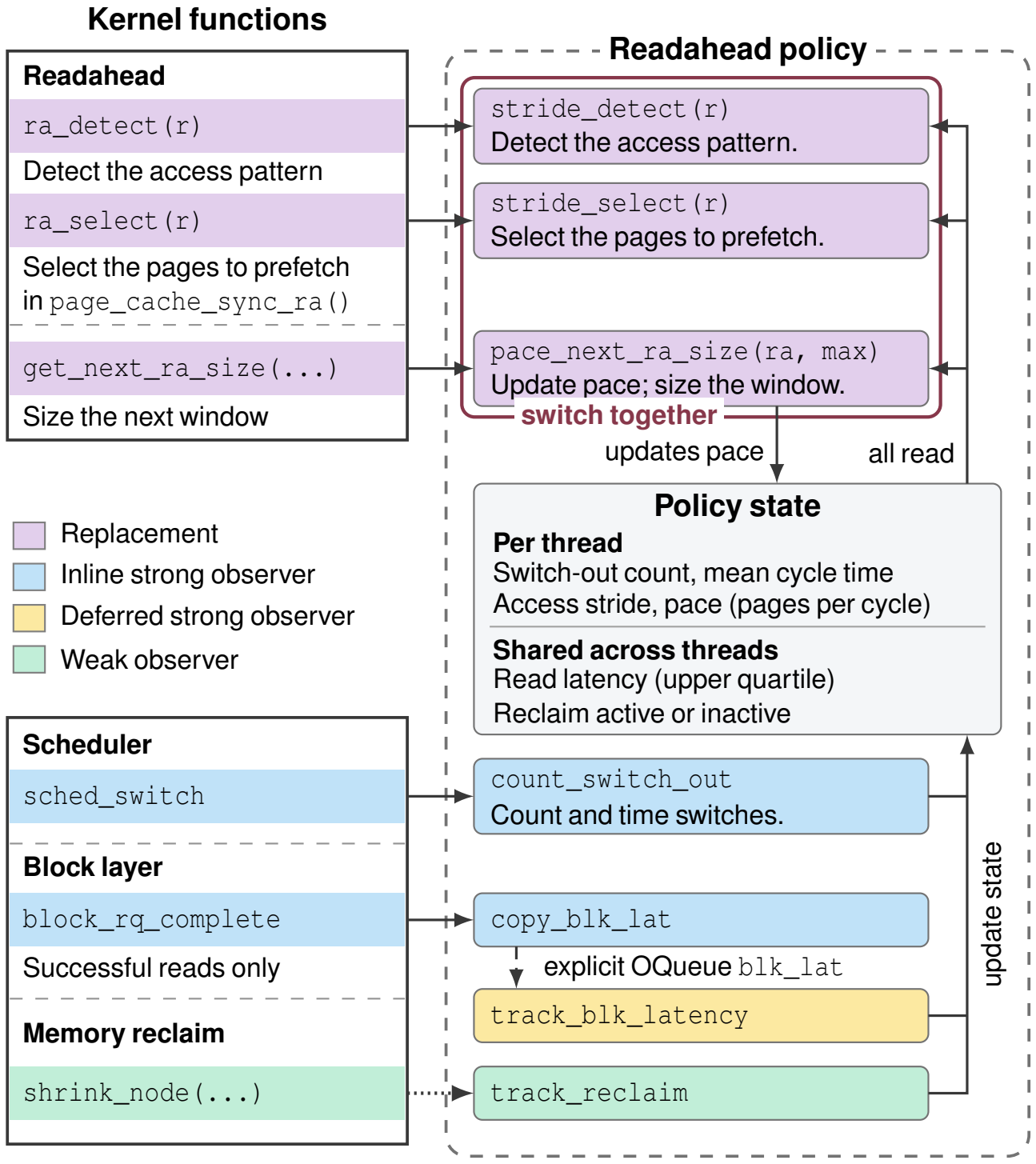

\Framework{} uses the kernel's own function boundaries
as a common interface across subsystems.
Functions that compute decisions can be made
\emph{replaceable}, while \emph{OQueues} expose function
calls, returns, and explicitly marked events to
\emph{observers}.
A \emph{policy} combines observers and replacements
across subsystems and is installed and revoked as a unit.
Exposing additional decisions or events requires only
a few annotations.
Figure~\ref{fig:design:lifecycle} illustrates the design
using the readahead policy.

\subsection{OQueues: Observing Kernel Behavior}
\label{sec:design:observe}

The scheduler already identifies the outgoing and incoming
tasks at every context switch. The readahead policy can use this information to estimate how frequently a specific reader task runs. Another policy might use the same events to account for the CPU time consumed by an application. 
The scheduler need only expose the event. Each policy can decide
what to compute from it and how long to retain the result.

\mypar{Exposing an event through OQueues.} OQueues are named queues of typed events.
Any kernel code that records an event is a \emph{producer}.
One or more \emph{observers} can independently consume the
events on a queue. \Framework makes functions \emph{observable} by providing one OQueue for calls and their arguments and
another for return values.
In the simplest case, the call
itself conveys all the information a policy needs. For
example, the readahead policy estimates reclaim activity
by counting calls to \texttt{shrink\_node}.

Occasionally, the event of interest occurs within a function and is neither an argument nor a result.
Observing only the function's entry and exit would miss the event (e.g. counter updates) embedded in the function. 
A developer or agent can expose it by defining an \emph{explicit OQueue} and recording the counter value each time it changes. Any policy interested
in these updates can then attach an observer to the queue.

\mypar{When to run an observer.}
Consider what happens when a read completes. The readahead
policy needs to record the latency while the request is
still available. It can afford to wait, however, before
incorporating the sample into its estimate of read latency.
Doing both at completion time would delay the kernel each
time it completes a read.

This example illustrates two choices an agent makes for
each observer. Can the policy tolerate missing some events?
If it needs every event, how much of the work must run in
the producer's context? \Framework{} provides three modes
of observation.

An \emph{inline strong} observer runs before the producer
continues. It cannot sleep, and the producer incurs the
execution cost of each such observer. This is a reasonable
choice for the scheduler events in
Figure~\ref{fig:design:lifecycle}. On each switch,
\texttt{count\_switch\_out} increments the outgoing thread's
count and updates the incoming thread's estimate of the
mean time between successive switch-ins. We refer to this
interval as a \emph{scheduling cycle}.

Two observers track I/O completions.
An inline observer, \texttt{copy\_blk\_lat}, copies
the latency and byte count of each successful read
into an explicit OQueue, \texttt{blk\_lat}, allowing
the kernel to free the original request immediately.
A \emph{deferred strong} observer, \texttt{track\_blk\_latency},
runs on a workqueue, where it can acquire a mutex and
sort recent samples to compute the upper quartile of
read latency. This estimate tolerates delayed and
reordered samples.

For reclaim, the policy needs only a rough indication of
recent activity. A \emph{weak} observer lets the policy
choose how often to do this work. In our example,
\texttt{track\_reclaim} periodically polls the call OQueue
of \texttt{shrink\_node} and counts the calls it finds since
the last poll. It may miss events if newer calls overwrite
older ones, but the kernel need not schedule work for every
reclaim attempt.

Each observer chooses its mode independently.
An agent can sample events from a function while a
deployed policy processes every call inline.
On Linux, weak observers can attach to probeable
functions on demand, while strong observation requires
a developer annotation (\S\ref{sec:impl:replaceable}).
\S\ref{sec:eval:overhead} measures producer overhead
as a function of observer count and type.

\subsection{Replaceable Functions: Changing Kernel Decisions}
\label{sec:design:modify}

The readahead policy now has access to information that its predecessors did not have.
How can it use this information to compute the readahead size or the pages to be prefetched?

Linux computes the window size in \texttt{get\_next\_ra\_size}. A developer marks each function \emph{replaceable}, retaining its original body as the default implementation. An agent supplies a replacement with the same signature. While the replacement is active, calls to the function invoke the replacement and return its result to the caller.

The signature determines what the caller must supply.
The replacement can supplement these arguments with any
state its observers have accumulated. In our example, the
replacement can look up the calling thread's scheduling
history even though neither function takes a thread
identifier as an argument. It can also invoke the default
implementation. Both replacements use the size Linux would
have chosen as an upper bound on the window they return.

\mypar{Choosing what to expose.}
The choice of function determines how much of a kernel operation an agent can change.
Linux computes the size of the readahead window in an explicit function.
Making it replaceable lets a policy change how far ahead to read, but replacing it does not let a policy prefetch a noncontiguous set of pages, such as strided access requires.
Supporting strided access means exposing two further decisions: how the kernel classifies a reader's access pattern, and \emph{which} pages it fetches.

Linux makes both of these decisions inline, inside \texttt{page\_cache\_sync\_ra}.
A developer exposes just those decisions by extracting each into a replaceable function whose default body contains the original logic (\texttt{ra\_detect} and \texttt{ra\_select} in Figure~\ref{fig:design:lifecycle}).
The developer can do the same for a compile-time constant: a function that initially returns a fixed limit can subsequently compute a different limit for each request using state maintained by the policy.

An agent can propose extracting a decision or exposing
a new observation point for developer review.
Each site can then be reused independently. For example,
once a developer exposes the detection and selection
decisions, an agent can explore different combinations
of access-pattern detection and prefetch algorithms.
\S\ref{sec:design:state} explains how the state a function
modifies constrains its replaceability.
\S\ref{sec:implementation} describes how developers
expose sites in Linux and Asterinas.

\subsection{Composing a Policy}
\label{sec:design:policies}

A policy is a collection of observers and replacements
that share state and are managed as a unit.
Each component can therefore rely on the others to
maintain and interpret shared state consistently.
Consider how the readahead policy in Figure~\ref{fig:design:lifecycle} combines
information from three subsystems to determine what to prefetch. 

\mypar{Observers and replacements share state.}
Two threads scheduled equally often may advance through their files at quite different rates.
To estimate each thread's pace, the policy combines information collected by a scheduling observer with information available to a replacement.

The observer counts how often each thread is switched out and tracks the mean duration of a scheduling cycle, measured from one switch-in to the next.
The replacement \texttt{pace\_next\_ra\_size} tracks the thread's progress through the file.
On its first call for a stream, it records the window start (\texttt{ra->start}) and the thread's switch-out count.
On subsequent calls, it divides the advance of the window start, in pages, by the intervening switch-outs and incorporates the result into a moving average of pages per scheduling cycle.
If the thread has not been switched out since the last call, it returns Linux's default window size.

\texttt{pace\_next\_ra\_size} combines this per-thread pace with a common estimate of read latency maintained by an I/O observer.
Dividing read latency by the thread's mean cycle duration gives the number of scheduling cycles a read spans.
Multiplying this by the thread's pace estimates how many pages the thread will consume during that time.
The policy adds a margin to accommodate variations in consumption and latency.

The other two replacements decide which pages to prefetch based on the estimated size.
\texttt{stride\_detect} records the gap between the thread's successive requests, and \texttt{stride\_select} places the pages along the detected stride instead of contiguously after the request.

A third observer tracks memory reclaim activity.
When reclaim is active, pages fetched too early may be evicted before use, so the policy omits the margin when growing the window.

\mypar{Changing a policy.}
An agent can change how the policy estimates read latency
or responds to memory pressure without modifying the
remaining components. Other changes require coordination.
For example, if the agent changes the units in which
it records a thread's pace, both replacements must
interpret the new estimate consistently.
\Framework{} therefore groups a policy's replacements
so they take effect and are revoked together.
Observers, however, can begin collecting samples while
Linux still sizes the windows, allowing the new policy
to build its estimates before taking over.
\S\ref{sec:live} describes how \Framework{} coordinates
this transition and handles revocation.

%% file: diagrams/lifecycle-revised2.tex
\begin{tikzpicture}[
  x=1cm,y=1cm,font=\scriptsize\sffamily,
  edge/.style={draw=black!78,line width=.6pt,->,>=latex},
  later/.style={edge,dash pattern=on 3pt off 2pt},
  poll/.style={edge,densely dotted,line width=.8pt},
  box/.style={draw=black!55,rounded corners=2pt,inner sep=0pt},
  info/.style={anchor=west,inner sep=0pt,font=\scriptsize\sffamily},
  code/.style={anchor=west,inner sep=0pt,font=\scriptsize\ttfamily},
  hdr/.style={font=\footnotesize\sffamily\bfseries,fill=white,inner sep=2pt},
  tag/.style={font=\scriptsize\sffamily,inner sep=1pt}
]
\definecolor{raInline}{HTML}{C0E2F8}
\definecolor{raLater}{HTML}{FCE9A1}
\definecolor{raPoll}{HTML}{C1EED8}
\definecolor{raReplace}{HTML}{E2CFEC}
\definecolor{raNote}{HTML}{87374A}
\definecolor{raPaper}{HTML}{F4F6F8}
 
\draw[black!78,line width=.7pt] (0,0) rectangle (3.3,-3.21);
\node[hdr] at (1.65,.27) {Kernel functions};
\node[info] at (.12,-.20) {\textbf{Readahead}};
\fill[raReplace] (.02,-.40) rectangle (3.28,-.84);
\node[code] at (.12,-.62) {ra\_detect(r)};
\node[info] at (.12,-1.01) {Detect the access pattern};
\fill[raReplace] (.02,-1.18) rectangle (3.28,-1.62);
\node[code] at (.12,-1.40) {ra\_select(r)};
\node[info] at (.12,-1.80) {Select the pages to prefetch};
\node[info] at (.12,-2.07) {in \texttt{page\_cache\_sync\_ra()}};
\draw[black!42,dashed] (.02,-2.26) -- (3.28,-2.26);
\fill[raReplace] (.02,-2.40) rectangle (3.28,-2.84);
\node[code] at (.12,-2.62) {get\_next\_ra\_size(...)};
\node[info] at (.12,-3.01) {Size the next window};
 
\def\raShift{-1.22cm}
 
\begin{scope}[yshift=\raShift]
\foreach \y/\col/\txt in {-2.78/raReplace/Replacement,-3.12/raInline/Inline strong observer,-3.46/raLater/Deferred strong observer,-3.80/raPoll/Weak observer}{
  \filldraw[fill=\col,draw=black!50] (.05,{\y+.11}) rectangle (.31,{\y-.11});
  \node[info] at (.43,\y) {\txt};}
 
\draw[black!78,line width=.7pt] (0,-4.28) rectangle (3.3,-7.80);
\node[info] at (.12,-4.50) {\textbf{Scheduler}};
\fill[raInline] (.02,-4.71) rectangle (3.28,-5.15);
\node[code] at (.12,-4.93) {sched\_switch};
\draw[black!42,dashed] (.02,-5.32) -- (3.28,-5.32);
\node[info] at (.12,-5.53) {\textbf{Block layer}};
\fill[raInline] (.02,-5.73) rectangle (3.28,-6.17);
\node[code] at (.12,-5.95) {block\_rq\_complete};
\node[info] at (.12,-6.36) {Successful reads only};
\draw[black!42,dashed] (.02,-6.60) -- (3.28,-6.60);
\node[info] at (.12,-6.90) {\textbf{Memory reclaim}};
\fill[raPoll] (.02,-7.16) rectangle (3.28,-7.60);
\node[code] at (.12,-7.38) {shrink\_node(...)};
\end{scope}
 
\draw[black!55,dashed,rounded corners=5pt,line width=.7pt]
  (3.62,0) rectangle (8.43,-9.12);
\node[hdr] at (6.03,0) {Readahead policy};
 
\newcommand{\raBox}[4]{%
  \draw[box,fill=#2] (3.85,{#1+.31}) rectangle (7.6,{#1-.31});
  \node[code] at (3.98,{#1+.14}) {#3};
  \node[info] at (3.98,{#1-.15}) {#4};}
 
\raBox{-.62}{raReplace}{stride\_detect(r)}{Detect the access pattern.}
\raBox{-1.40}{raReplace}{stride\_select(r)}{Select the pages to prefetch.}
\raBox{-2.62}{raReplace}{pace\_next\_ra\_size(ra, max)}{Update pace; size the window.}
\draw[raNote,rounded corners=3pt,line width=.8pt] (3.75,-.22) rectangle (7.70,-3.02);
\node[fill=white,inner sep=1.5pt,text=raNote,font=\scriptsize\sffamily\bfseries]
  at (5.05,-3.02) {switch together};
 
\begin{scope}[yshift=\raShift]
\draw[box,fill=raPaper] (3.85,-2.35) rectangle (8.2,-4.42);
\node[font=\footnotesize\sffamily\bfseries,inner sep=0pt] at (6.025,-2.55) {Policy state};
\node[info] at (4.0,-2.84) {\textbf{Per thread}};
\node[info] at (4.0,-3.10) {Switch-out count, mean cycle time};
\node[info] at (4.0,-3.36) {Access stride, pace (pages per cycle)};
\draw[black!36] (3.98,-3.53) -- (8.07,-3.53);
\node[info] at (4.0,-3.72) {\textbf{Shared across threads}};
\node[info] at (4.0,-3.98) {Read latency (upper quartile)};
\node[info] at (4.0,-4.24) {Reclaim active or inactive};
\end{scope}
 
\draw[edge] (7.92,-3.57) -- (7.92,-.62) -- (7.6,-.62);
\draw[edge] (7.92,-1.40) -- (7.6,-1.40);
\draw[edge] (7.92,-2.62) -- (7.6,-2.62);
\node[tag,anchor=east] at (7.86,-3.32) {all read};
\draw[edge] (6.35,-2.93) -- (6.35,-3.57);
\node[tag,anchor=east] at (6.29,-3.32) {updates pace};
 
\begin{scope}[yshift=\raShift]
\raBox{-4.93}{raInline}{count\_switch\_out}{Count and time switches.}
\draw[box,fill=raInline] (3.85,-5.73) rectangle (7.6,-6.17);
\node[code] at (3.98,-5.95) {copy\_blk\_lat};
\draw[later] (4.20,-6.17) -- (4.20,-6.52);
\node[info] at (4.42,-6.345) {explicit OQueue \texttt{blk\_lat}};
\draw[box,fill=raLater] (3.85,-6.52) rectangle (7.6,-6.96);
\node[code] at (3.98,-6.74) {track\_blk\_latency};
\draw[box,fill=raPoll] (3.85,-7.16) rectangle (7.6,-7.60);
\node[code] at (3.98,-7.38) {track\_reclaim};
 
\draw[edge] (7.6,-7.38) -- (7.92,-7.38) -- (7.92,-4.42);
\draw[black!78,line width=.6pt] (7.6,-6.74) -- (7.92,-6.74);
\draw[black!78,line width=.6pt] (7.6,-4.93) -- (7.92,-4.93);
\node[tag,anchor=west,rotate=90] at (8.14,-6.55) {update state};
 
\foreach \y in {-4.93,-5.95}
  \draw[edge] (3.3,\y) -- (3.85,\y);
\draw[poll] (3.3,-7.38) -- (3.85,-7.38);
\end{scope}
\foreach \y in {-.62,-1.40,-2.62}
  \draw[edge] (3.3,\y) -- (3.85,\y);
\end{tikzpicture}%
 

%% file: src/impl.tex
\section{Implementation}
\label{sec:implementation}

We implement \Framework in Linux (\ourlinux) and in Asterinas (\ourasterinas).

\subsection{OQueues}
\label{sec:impl:oqueue}

An OQueue has a unique path name and an element type.
The type specifies the element's name and size, a CBOR
encoder for serializing elements to userspace, and an
optional function that converts raw timestamps when
elements are copied out.
The producer operation (\texttt{oqueue\_produce()}) is
lock-free and can run in any context, including NMI
handlers.

\mypar{Timestamps.}
Observers often need the time of an event, but reading a clock such as \texttt{ktime\_get\_mono\_fast\_ns} on every produce would dominate the cost of observing a short function.
Reading the cycle counter (\texttt{rdtsc}) is much cheaper, and on processors with a constant, nonstop TSC (\texttt{X86\_FEATURE\_CONSTANT\_TSC}, \texttt{X86\_FEATURE\_NONSTOP\_TSC}) the cycle count is sufficient to compute the time later.
When an OQueue has only weak or deferred strong observers, a produce therefore records the cycle count, and the count is converted to nanoseconds when the element is copied out.
Inline observers run during the produce, so the produce reads the clock once and all inline observers that request a timestamp share the result.

\mypar{Per-CPU Rings and Userspace Access.}
Weak-observer history resides in bounded, lock-free per-CPU rings that never stall on a reader, so weak observers tolerate loss, get ordering only within a CPU, and correlate across CPUs by timestamp; length is configurable per OQueue.
\texttt{oqueuefs}, a file system, exposes each observed OQueue to userspace as files for strong observation, weak observation, and metadata.

\subsection{Preparing the Kernel}
\label{sec:design:oses}

\begin{figure}[t]
\setlength{\abovecaptionskip}{-10pt}
\setlength{\belowcaptionskip}{-10pt}
\centering
\input{diagrams/sched}
\caption{Pseudocode for a scheduler policy under the state rules; red lines are data tags. \Framework's trusted boundary must enforce that kernel state is always accurate.}
\label{fig:impl:sched}
\end{figure}

\mypar{Per OS.}
\Framework needs two facilities from an OS.
The first is patchable no-ops at function entry and exit, which let \Framework attach observers, replacements, and rewriters to a running kernel.
The second is an eBPF runtime, so that a policy is verified before it runs.
Both are widely available: LLVM and GCC can emit patchable no-ops (for Rust, behind a nightly compiler flag), C and Rust both have eBPF libraries, and our OQueue implementation works in any OS written in C or in a language that can call the C ABI.
The expensive part is tagging the OS's data structures (\S\ref{sec:design:state}).
For each structure, a developer assigns a class and an ordering tag, tags the functions that write it, and supplies a rebuild function if the structure is reconstructible; Figure~\ref{fig:impl:sched} shows the tags for a run queue.
We found that agents are capable of largely automating tagging, though human review is required to form a trusted boundary.

\mypar{Per site.}
A developer annotates functions as replaceable, arg-rewritable and strongly observable, since these choices have performance costs during exploration, and adds explicit OQueue production sites for decision and observation points inside a function.
Much of this can be automated: an agent given the policy survey~\cite{qin-policies} identified all referenced decision points and marked functions replaceable and observable as necessary.
The effort accrues per decision point, not per policy or subsystem as for a bespoke extension framework; we measure it in \S\ref{sec:eval:coverage}.
Runtime patching such as livepatch~\cite{livepatch} can insert the annotating macros at runtime; without it, developers must expose as many functions as they can at build time.

\subsection{Preparing Linux for Policy Evolution}
\label{sec:impl:linux}

\mypar{Exposing observation points.}
Observation points are exposed as patchable targets where OQueue library calls can be inserted. 
Linux provides out-of-the-box support for this  via \texttt{fprobe}s~\cite{fprobe} to observe
function entry and exit through ftrace's compiler-inserted
hooks (\texttt{-pg}/\texttt{-mfentry}).
These hooks remain patched to no-ops until an observer
attaches. Weak observers therefore see only events
produced after attachment.

Strong observation requires a one-line annotation,
\texttt{OQUEUE\_STRONG\_OBSERVABLE(fname)}, which
records the function's address in a linker section.
Strong observers can attach only to functions listed
in this section.

Developers can also expose events that do not coincide
with function calls, such as updates to kernel state.
\texttt{OQUEUE\_DECLARE} and \texttt{OQUEUE\_DEFINE}
create a never-inlined no-op function that
\texttt{OQUEUE\_PRODUCE} invokes and to which OQueue library calls can be injected.

\mypar{Reducing observation overhead.}
To avoid fprobe overhead on hot paths, we use
\emph{static sites} at \texttt{OQUEUE\_PRODUCE} sites,
at the entry and exit of functions wrapped with \texttt{ZAPOS\_REPLACEABLE}, and
at functions marked \texttt{OQUEUE\_FN\_ENTRY}.
Each site uses a static branch patched to a no-op
until an observer attaches. Once enabled, the site
produces events directly without calling an fprobe trampoline. When unobserved,
\texttt{OQUEUE\_PRODUCE} also avoids evaluating
its arguments by placing argument evaluation within the branch.

\mypar{Exposing decision points.}
\label{sec:impl:replaceable}
A developer makes a function replaceable or arg-rewritable
by wrapping its signature in a macro, leaving
its callers unchanged (Figure~\ref{fig:patch}, Appendix~\ref{sec:patch}).
During development we exposed 94 replaceable functions in \ourlinux{} 
corresponding to a subset of policies identified in
the Linux policy study~\cite{qin-policies}.
94 functions and the policies reported in the
introduction.

When the compiler inlines a function, it eliminates
the call site needed to observe or replace it.
A developer can prevent inlining by marking the
function \texttt{noinline}, or extract the decision
into a separate \texttt{noinline} function.

\mypar{Extending a running kernel.}
\label{sec:impl:livepatch}
We use Linux's \texttt{livepatch}~\cite{livepatch}
to expose additional observation and decision points
without rebooting the kernel. A small patch introduces
the necessary annotations or extracts an inline
decision into a separate function. Livepatches can
also remove existing sites and can themselves be
removed.

Applying a livepatch takes seconds. Linux switches
each task to the patched implementation only when
none of the affected functions is on its stack.
At fleet scale, some kernel threads may fail to
transition~\cite{klp-scale,livepatch}.
We therefore annotate known decision points at build
time and reserve livepatching for additional sites
identified during policy search.
For our initial implementation many policies were enabled through livepatches to isolate the development cost per decision point.
\S\ref{sec:eval:spp} quantifies the effort in exposing new decision points.

\mypar{Classifying kernel state.}
\label{sec:impl:phos}
To determine which functions an eBPF policy may
replace, we must identify the kernel data structures
each function can modify, directly or indirectly.
In \ourlinux{}, developers use macros to associate
each data structure with its writers, specify its
class and ordering, and supply a reconstruction
function where needed.

For the kernel configuration we evaluate, we scanned
the compiled kernel's call graph for writes through
list, tree, xarray, IDR, bitmap, slab, and page
allocator primitives. We identified 3,953 write sites
across 2,778 functions and associated 2,475 sites
with 655 logical data structures.

Eight agents examined the writers of these structures
in parallel and proposed classifications, which we
reviewed. Of the 655 structures, 548 are protected,
66 are reconstructible, and 41 are caches
(Table~\ref{tab:inventory}, Appendix~\ref{sec:inventory}).
We conservatively treat the remaining 1,478 write
sites in drivers, sound, architecture-specific code,
cryptography, and libraries as protected.

This classification effort is amortized across
policies. Once the tags are in place, determining
whether a new function can be replaced reduces to
a reachability query over the kernel's call graph.
\S\ref{sec:eval:recovery:replay} measures the cost
of rebuilding structures and purging caches upon
revocation.

\subsection{Asterinas Implementation}
\label{sec:impl:others}

Asterinas has neither fprobes nor livepatch, and is written in Rust.
We add eBPF support through the \texttt{rbpf} crate~\cite{rbpf}.
To implement \Framework, we use an LLVM pass to make all non-static functions weak observable through the same no-op patching technique we use in Linux.
For strong observation, replaceable functions, and event or explicit OQueues, we provided explicit macros that register the OQueue and create a no-op target to patch.
Adding annotations and refactoring code to expose decision points added 1,968 lines and removed 260 across 73 files.
The macro definitions added 444 lines.

%% file: diagrams/sched.tex
\begin{tikzpicture}[
    font=\scriptsize\sffamily,
    title/.style={font=\footnotesize\bfseries\sffamily, anchor=south west, inner sep=1pt},
  ]
  \pgfmathsetmacro{\cw}{0.99*\columnwidth/28.45274}
  \def\rh{0.38}

  \newcommand{\codecol}[2]{%
    \foreach \c/\i/\t [count=\n from 0] in {#2} {%
      \node[anchor=north west, minimum width=\cw cm, minimum height=\rh cm,
            inner sep=0pt, fill=\c, text width=\cw cm-4pt, font=\scriptsize\ttfamily]
        at (0, #1-\n*\rh) {\hspace*{2pt}\hspace*{\i\dimexpr0.5em\relax}\t};%
    }%
  }
  \definecolor{io}{HTML}{AED6F1}
  \definecolor{rp}{HTML}{D7BDE2}
  \definecolor{tg}{HTML}{F5B7B1}

  \codecol{0}{
    tg/0/{ZAPOS\_PROTECTED(struct rq)},
    tg/0/{ZAPOS\_WRITER(struct rq, enqueue\_task)},
    white/0/{\textbf{enqueue\_task}(rq, p, flags):},
    white/1/{insert p into rq->tasks},
    white/0/{\textbf{pick\_next\_task}(rq, prev):},
    white/1/{p = choose\_next(rq, prev)},
    white/1/{remove p from rq->tasks; return p}}
  \draw[thick] (0,0) rectangle (\cw,-7*\rh);

  \node[title] at (0, -7*\rh-0.58) {(a) Policies restricted by data tags};
  \node[anchor=north west, inner sep=2pt, draw=red, font=\scriptsize\sffamily, text width=\cw cm-2*2pt-2*\pgflinewidth]
    at (0,-7*\rh-0.68) {\textcolor{red}{$\times$ rejected:} replacing \texttt{enqueue\_task} would write protected \texttt{rq->tasks}};

  \pgfmathsetmacro{\yb}{-7*\rh-1.75}
  \node[title] at (0, \yb) {(b) Scheduler policy preserving kernel state};
  \codecol{\yb}{
    io/0/{OQUEUE\_DEFINE(enqueue\_task\_events, rq, p, flags)},
    white/0/{\textbf{enqueue\_task}(rq, p, flags):},
    io/1/{OQUEUE\_PRODUCE(enqueue\_task\_events, rq, p, flags) {\sffamily$\rightarrow$} observer},
    white/1/{insert p into rq->tasks},
    white/0/{\textbf{pick\_next\_task}(rq, prev):},
    rp/1/{p = pick\_next\_policy(rq, prev) {\sffamily$\leftarrow$ reads}},
    white/1/{kernel: remove p from rq->tasks; return p}}
  \draw[thick] (0,\yb) rectangle (\cw,\yb-7*\rh);

  \pgfmathsetmacro{\yl}{\yb-7*\rh-0.12}
  \node[anchor=north west, inner sep=2pt, fill=io, font=\scriptsize\sffamily] at (0,\yl) {strong observer};
  \node[anchor=north west, inner sep=2pt, fill=rp, font=\scriptsize\sffamily] at (2.35,\yl) {replacement};
\end{tikzpicture}

%% file: src/evaluation.tex
\section{Evaluation}
\label{sec:evaluation}

Our evaluation of \Framework addresses these questions:
\begin{enumerate}[topsep=0pt,itemsep=0pt]
    \item How much of the policy surface of Linux and Asterinas can \Framework make replaceable, and at what cost in kernel changes? (\S\ref{sec:eval:coverage})
    \item Can agents use \Framework to find policies specialized to an application, and how large are the benefits? (\S\ref{sec:eval:novel}, \S\ref{sec:eval:policy-evolution})
    \item Can \Framework replace policies while an application runs? (\S\ref{sec:eval:policy-evolution})
    \item Overhead of OQueues and replaceable functions? (\S\ref{sec:eval:overhead})
    \item Cost of revoking a policy in a running application? (\S\ref{sec:eval:recovery:replay})
\end{enumerate}

\subsection{Methodology}
\label{sec:eval:method}
\label{sec:eval:testbed}

All policy search experiments use the same loop: a Claude agent proposes a set of policies, \Framework loads the set into a running guest, and a harness measures the application.
The agent's prompt describes the guest's hardware and the \Framework API, and gives no hints about which policies to change or which heuristics suit the application.
It also gives general tuning practices, such as how to tell whether a change significantly affects a workload, and encourages the agent to combine signals from several subsystems.
Unless noted, a speedup compares a policy set with the default policies on the same kernel, measured on the workload the search ran on.
Each experiment states its model and search budget.

\paragraph{Testbed.}
Experiments ran in QEMU/KVM guests with pinned vCPUs on three hosts: a \emph{server} (Intel Xeon E5-2680~v4, 28 hardware threads, 62~GiB), a \emph{workstation} (Intel i9-14900K, 24 cores, 128~GiB), and a \emph{CloudLab~\cite{cloudlab} node} (Intel Xeon E5-2660, 40 cores, 164~GiB).
The coverage experiments (\S\ref{sec:eval:coverage}) and the RocksDB searches (\S\ref{sec:eval:ycsb-search}) ran on the server in guests with 4 vCPUs and 4~GiB; \ourasterinas guests had 16~GiB because upstream Asterinas crashes under memory pressure.
The per-application searches (\S\ref{sec:eval:novel}) ran on the CloudLab node in guests with 32 vCPUs on two NUMA nodes and 12--48~GB.
The remaining experiments ran on the workstation: SQLite on \ourasterinas (\S\ref{sec:eval:asterinas}) in a guest with 4 vCPUs and 4~GiB, the overhead benchmarks (\S\ref{sec:eval:overhead}) with one vCPU per producer thread, and the recovery experiments (\S\ref{sec:eval:recovery:replay}).

\subsection{Replacing policies across the OS}
\label{sec:eval:coverage}
\input{src/eval/eval_spp}

\subsection{Specializing policies for real workloads}
\label{sec:eval:novel}

\begin{table*}[t]
\centering
\footnotesize
\begin{tabular}{@{}lllllcc@{}}
\toprule
Application & Workload & Perf metric & Policies changed & \ourlinux changes & TuxBot  & \textbf{\Framework} \\
\midrule
XSBench~\cite{xsbench}   & 200M lookups & Runtime       & Hugepage allocation, NUMA placement & 2 replaceable functions            & 1.28$\times$ & \textbf{1.35$\times$} \\
DLRM~\cite{dlrm}      & Criteo click dataset & p99 latency       & Heap trimming, hugepage allocation  & 1 replaceable function             & 3$\times$ & \textbf{3.75$\times$} \\
DuckDB~\cite{duckdb} & TPC-H SF50~\cite{tpch} & Runtime          & File readahead                      & 1 replaceable function, 1 OQueue      & 1.68$\times$ & \textbf{1.71$\times$} \\
nginx~\cite{nginx}     & Wikimedia CDN trace & p99 latency           & Page cache replacement              & 1 replaceable function      & 1.00$\times$ & \textbf{3.1$\times$} \\
Coding agents       & Multi-SWE-bench tasks & Runtime        & CPU scheduling between cgroups      & 1 replaceable function, 1 OQueue  & 1.02$\times$ & \textbf{1.13$\times$} \\
\bottomrule
\end{tabular}
\caption{OS policy specialization for different applications. TuxBot~\cite{tuxbot} tunes exposed kernel parameters while \Framework enables agents to modify any OS policy.}
\label{tab:specialization}
\end{table*}

We use \Framework to specialize \ourlinux for five applications that stress different parts of the kernel (Table~\ref{tab:specialization}).
For each application, a Claude Opus 5.5 agent searches for 4 hours for a set of policies that improve the target metric (runtime/throughput/latency).
The agent attaches eBPF policies to the OQueues and replaceable functions that \ourlinux already exposes, and it can propose a new one when a policy needs a signal or a decision that is not yet exposed.

\mypar{Each application benefits from a different policy.}
DLRM, for instance, benefits from a policy for \texttt{brk}. Its allocator grows the heap for each batch's tensors and shrinks it afterwards, so every batch pays to unmap the pages, flush TLBs, and fault the pages back in. The policy detects repeated heap shrinkage and regrowth
and suppresses further shrinking so the allocator can
reuse memory.
nginx benefits from a page-cache replacement policy
that favors frequent over recent accesses.
Likewise, coding agents benefit from changing the CPU scheduler to a Shortest Predicted Runtime First (SPRF) algorithm. These agents alternate between reasoning and invoking
tools, whose runtimes range from under a second for
\texttt{grep} to several minutes for \texttt{cmake}.
Linux divides CPU time equally among the agents'
cgroups, slowing short and long steps alike under
contention.
SPRF favors steps that have consumed little CPU time
and ranks the rest by their predicted remaining time,
estimated from the CPU time of prior runs of the same
command.

\mypar{Tuning alone is insufficient.} 
We compare against TuxBot~\cite{tuxbot}, which tunes existing kernel parameters for each application. The results are in Table~\ref{tab:specialization} and show that \Framework is able to extract substantial additional performance over TuxBot.  
For XSBench and DuckDB, TuxBot reaches 1.28$\times$ and 1.68$\times$, close to the 1.35$\times$ and 1.71$\times$ of the specialized policies, because a global setting approximates what their policies do.
More importantly, for nginx and the coding agents, tuning offers no speedup.

\mypar{Exposing a new policy is cheap.}
Across the five applications, the agent marked five new replaceable functions and added two OQueues. These changes add 10--107 lines each and 236 lines in total. One of them, the huge page decision during a page fault, was added for XSBench and then reused for DLRM. The policies themselves are 147--361 lines of eBPF.

\subsection{Live policy replacement}
\label{sec:eval:policy-evolution}

We study \Framework's ability to replace policies while applications run.
An agent generates policy sets and swaps them into the kernel beneath a running RocksDB~\cite{rocksdb1} on \ourlinux and a running SQLite~\cite{sqlite} on \ourasterinas, adapting to workload.

\subsubsection{\ourlinux}
\label{sec:eval:ycsb-search}

\begin{figure}[t]
  \centering
  \setlength{\belowcaptionskip}{-10pt}
  \includegraphics[width=.9\columnwidth]{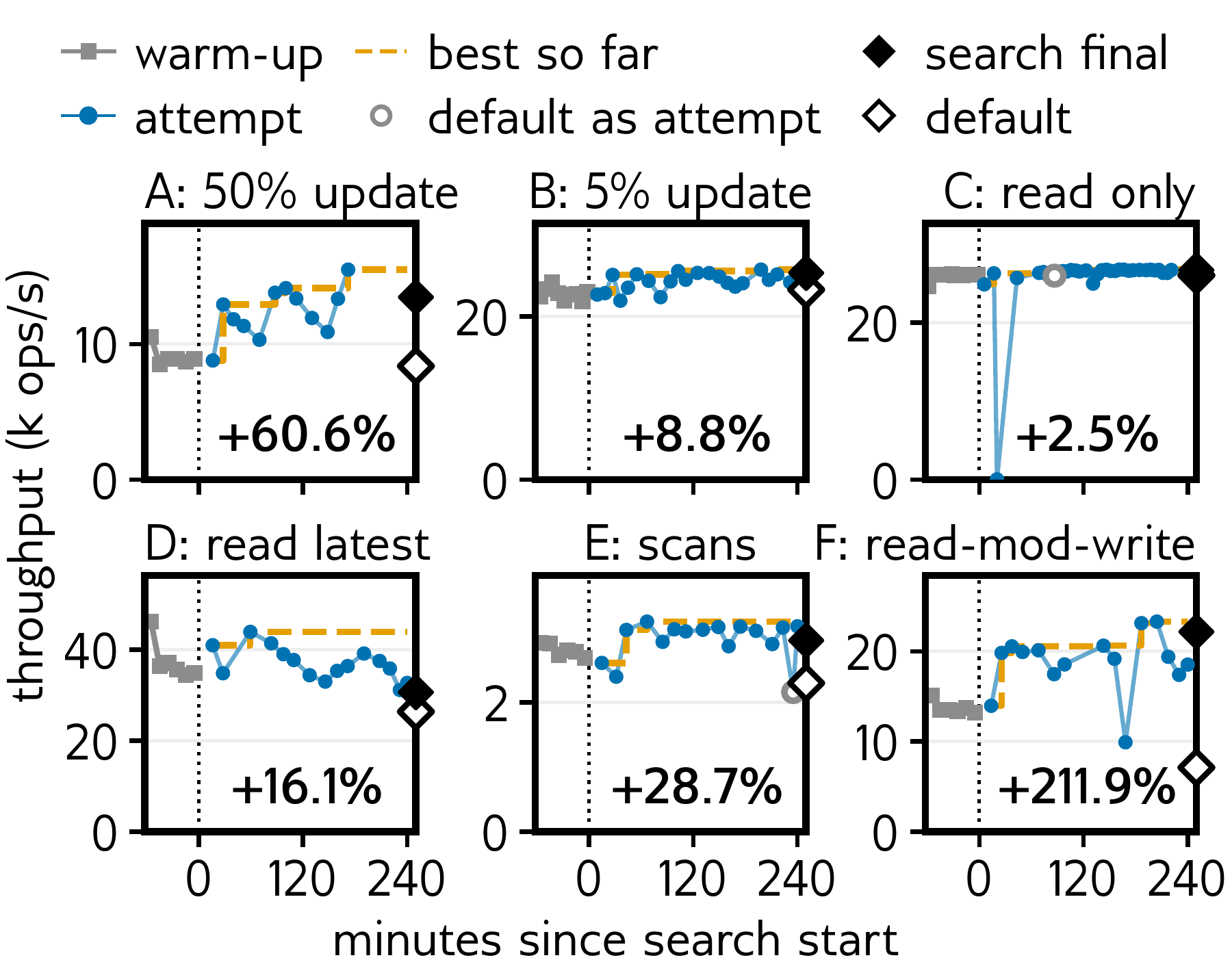}
  \caption{Live policy search for RocksDB under each of six YCSB workloads. Gray areas are the warm-up with the default policies and blue points are evolved sets. Diamonds and the text show the final end-to-end performance with the agent-specialized best policy set and the default policy set.}
  \label{fig:ycsb-search}
\end{figure}

\label{sec:eval:ycsb-search:design}

\mypar{Experimental setup.}
RocksDB holds 8 million records (100-byte fields) and serves a YCSB~\cite{ycsb} client. It uses buffered I/O, so its performance depends on the kernel's page cache, reclaim, and block-layer policies. We run one four-hour search for each of the six YCSB workloads. An agent continuously proposes a new set of policies that is swapped into the running kernel and scored over the following ten minutes. The objective is throughput; latency is recorded but not scored.

\label{sec:eval:ycsb-search:results}
\mypar{Results.}
Figure~\ref{fig:ycsb-search} shows the search for each YCSB workload. Across the six searches, the agent replaced 114 candidate policy sets, and
\textit{none} of the swaps crashed RocksDB or any other process in the guest.
Of the 114 sets, 91 combine two or more policies, and 81 load a BPF policy, a livepatch, or a module. For every workload, the nominated set beats the default policies in the final measurement by 1.03$\times$ (workload C) to 3.1$\times$ (F). Four of the six winning sets use a replacement that no existing knob offers, and five combine several policies. 
For YCSB~A, the winning set replaces mq-deadline's dispatch decision so that large compaction writes no longer queue ahead
of small reads. 
For YCSB~C, the agent replaces page cache replacement with an S3-FIFO-style policy~\cite{s3fifo} and also changes the free-memory reserve; each
change alone gives 1.01$\times$, and the two together give 1.03$\times$.

\begin{figure}[t]
  \centering
  \includegraphics[width=\columnwidth]{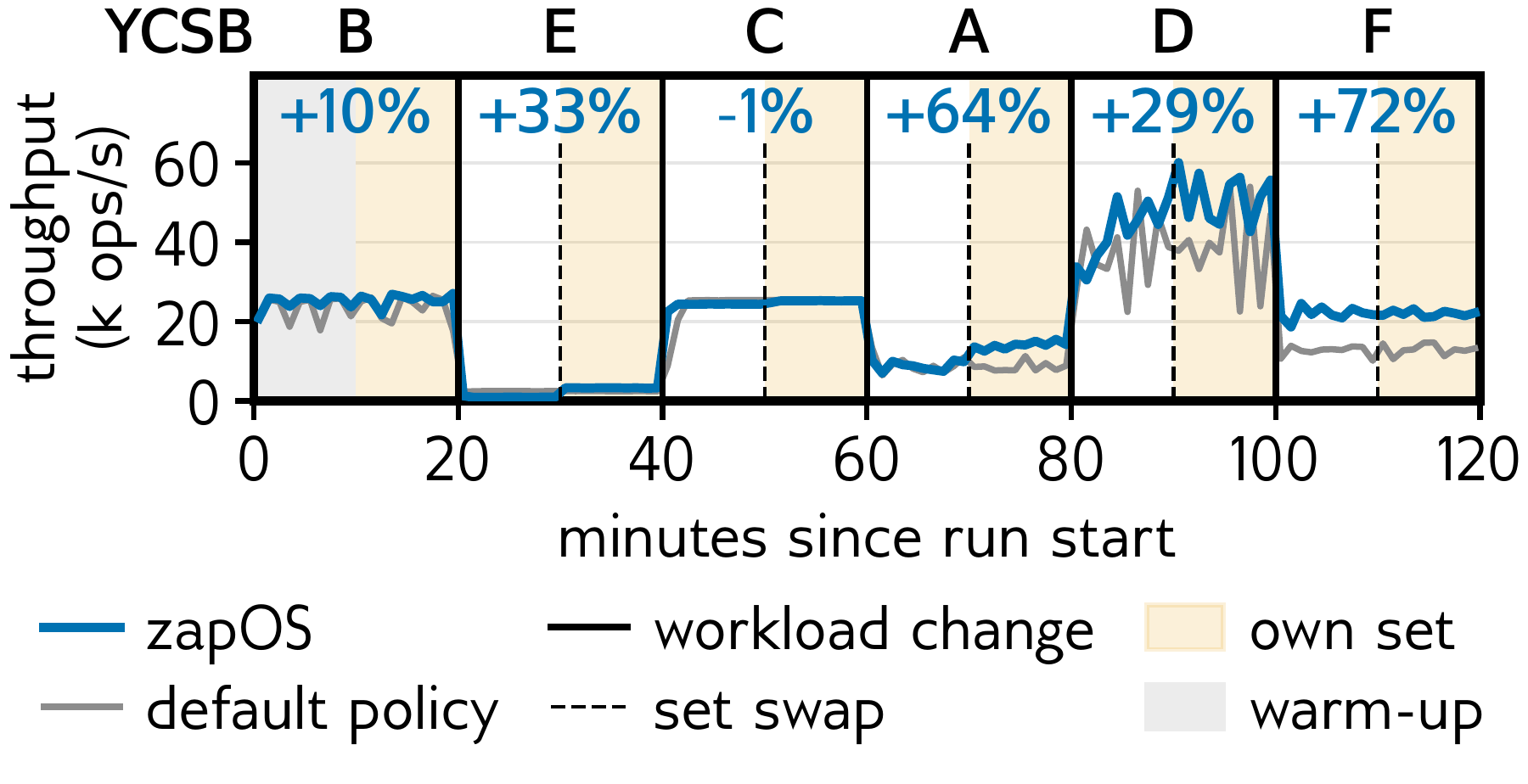}
  \caption{RocksDB throughput in shuffled YCSB workloads}
  \label{fig:phase-timeline}
\end{figure}

\mypar{Replacement versus tuning.}
To separate the contribution of replacement from that of tuning, we measure each nominated set with only its parameter settings applied.
For B and C, the parameters alone give 1.07$\times$ and 1.02$\times$, against 1.09$\times$ and 1.03$\times$ for the full sets.
Replacement matters for A and E: the parameters alone give 1.29$\times$ and 1.05$\times$, and the full sets give 1.46$\times$ and 1.36$\times$.

\mypar{Changing policies as workloads evolve.}
The best-performing policy sets differ by workload, so we measure \Framework as it switches the kernel to the best policy set for the current workload as the workload
changes. We run the six workloads in a random order. Each workload runs for 20~minutes: the first 10 with the
previous workload's set still installed, and the next 10 after we swap in its own. 
Unloading a set of policies took a median of 0.7\,s (at most 2.0\,s) and loading the next a median of 1.3\,s (at most 2.6\,s), and RocksDB kept
serving requests throughout. 
Figure~\ref{fig:phase-timeline} shows a timeline for the run. 
The percentage above each specialized segment compares its mean throughput with that of the same window of a run that keeps the default
policies. In most segments, the specialized set has higher or steadier throughput than the default, so the few seconds a policy change takes are
small compared to its benefit. This opens the door to runtime workload phase detection, characterization, and optimal policy installation by recognizing an optimal policy for distinct phases or workloads.

\subsubsection{\ourasterinas}
\label{sec:eval:asterinas}

We use a synthetic SQLite workload where each request is a process.
Eight workers loop, and each iteration forks a child that opens a 512~MB SQLite database (500,000 rows of about 1~KB), performs 20 point lookups with Zipf(0.9) popularity and a 100-row range scan, writes in 5\% of requests, and exits.

\mypar{Results.}
An agent searched for 2.5 hours on a kernel that was booted once, loading and removing every policy at runtime.
Its best set raises throughput by 5.05\% and lowers p99 latency by 27\%.
The set combines three policies.
The first maps one page per fault on the database mapping unless recent faults in the same file were adjacent, in which case it maps a 16-page window.
The second runs a newly forked child before its queued siblings.
The third adds and tunes a TLB-flush threshold equivalent to Linux's \texttt{tlb\_single\_page\_flush\_ceiling}, which Asterinas does not have.
Stock Asterinas exposes no relevant runtime parameters, so there is no tuning-only baseline.

\subsection{\Framework Overheads}
\label{sec:eval:overhead}

\begin{figure}[t]
    \centering
    \includegraphics[width=.9\columnwidth]{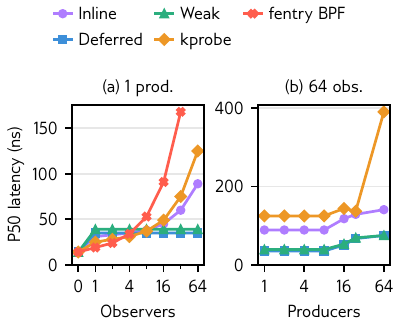}
    \caption{Call latency of an observed function varying the number of producers and observers.}
    \label{fig:e2-obs-lat}
\end{figure}
\mypar{Cost of observers.}
OQueues have no cost when there are no observers. The first inline observer adds 18~ns to a call and each further one 0.9~ns; deferred and weak observers add 22 and 26~ns regardless of how many attach (Figure~\ref{fig:e2-obs-lat}).
A kprobe or fentry eBPF program costs less for one observer (12 and 6~ns) but 1.6 and 4.8~ns for each further one, so inline observers are cheaper beyond about 8.
Costs hold up to 8 producer threads and rise by 13--15~ns at 16 and 27--40~ns at 64, where kprobes degrade to 391~ns with 64 probes.

\mypar{Cost of a replaceable function.}
Under a mixed workload, replacing 29 hot kernel functions with copies of their own code adds a median of 4.8~ns per call (under 14~ns for three quarters, at most 46~ns).
eBPF replacements add 15--52~ns on the four functions we compared.
In isolation, \texttt{folio\_mark\_accessed()} costs 2.4~ns unreplaced, 3.9~ns with a module, and 7.7~ns with eBPF.

\subsubsection{Impact of Recovery During Online Evolution}
\label{sec:eval:recovery:replay}
\begin{figure}[t]
    \centering
    \setlength{\belowcaptionskip}{-10pt}
    \includegraphics[width=.9\columnwidth]{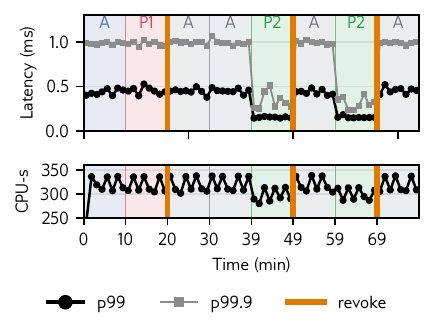}
    \caption{The \texttt{memcached} policy search with revocation on every proposal. Policy version indicated by the top label: A is the baseline; P1 and P2 are two policies proposed by the agent.}
    \label{fig:eval:run7-rebuild}
\end{figure}

\mypar{Cost of recovery.}
We revoke policies at fixed intervals while an agent tunes scheduler policies for \texttt{memcached} running beside a kernel build (Figure~\ref{fig:eval:run7-rebuild}).
Each revocation purges every cache and runs every rebuild function, and causes a latency burst of about 20~ms that affects fewer than 40 requests.

\mypar{Revocation by a guard.}
Two DuckDB~\cite{duckdb} clients run TPC-H~\cite{tpch} queries in a 1~GiB guest, and an OQueue tells the kernel which query each is running.
The agent proposed a guard that requires two queries to run together when their profiled peak memory fits in 85\% of available memory, and an eBPF policy that holds Q18 while Q9 runs, cutting Q9's median response time from 3.37~s to 1.57~s at a 1\% cost to Q18.
When the clients switch to Q1 and Q6, which fit in memory together, the policy still holds the second query, and the guard revokes it.

%% file: src/eval/eval_spp.tex
\label{sec:eval:spp}

\begin{figure}
    \setlength{\belowcaptionskip}{-10pt}
    \centering
    \includegraphics[width=1\columnwidth]{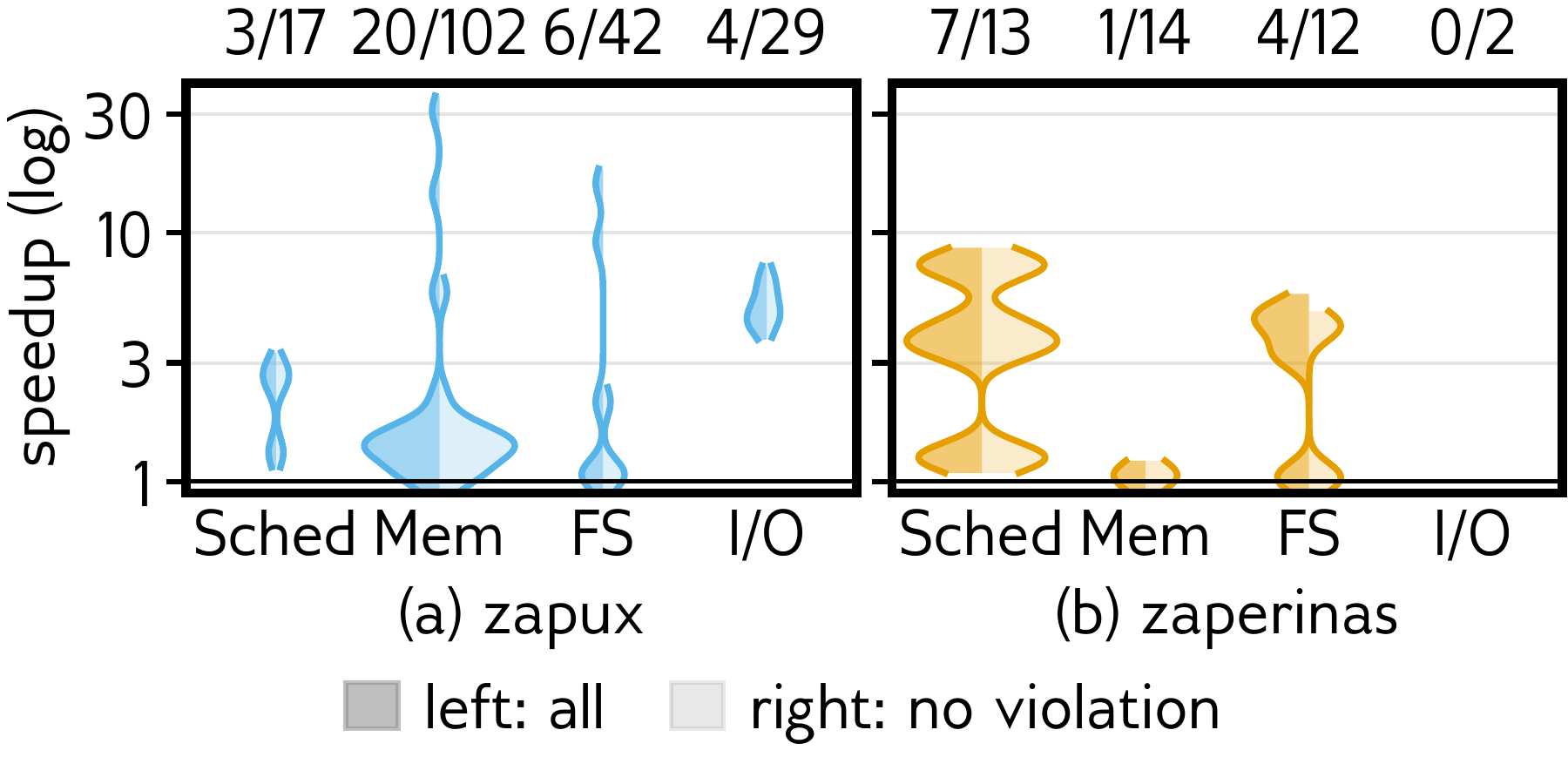}
    \caption{Speedup over the default policy for each replaced policy, by subsystem (log scale). The fraction above each group is the number of policies that improved significantly out of the number searched.}
    \label{fig:spp_violin}
\end{figure}

The Policies in Linux database~\cite{qin-policies} lists 343 policies, of which 152 cannot be replaced at runtime in Linux~7.0.
We introduced kernel changes that make all 152 replaceable with \Framework: each marks an existing function replaceable, extracts an inline decision or constant into a replaceable function, or adds a decision point where none existed.
The changes total 2,082 lines (1,744 added, 338 removed).
Of the 152 policies, 63 are exposed by annotations we added directly to the \ourlinux tree and 89 by livepatches, each of which changes at most 85 lines (median 14).
Table~\ref{tab:all152} in Appendix~\ref{sec:all152} lists every policy and the size of its change.

We use a Claude Sonnet 5.5 agent to implement specialized policies using \Framework. 
We selected the 190 of the 343 policies that are present in our \ourlinux build configuration, need no special hardware, and are performance decisions (rather than e.g. security), and 41 equivalent policies in \ourasterinas.
Out of the 190 policies, 78 exercised policies that are not tunable on Linux~7.0.
For each policy, the agent is given a microbenchmark that is sensitive to the policy, running alongside a stressor such as \texttt{stress-ng}, and may propose five replacements.
Each proposal is attached to the running guest and measured three times without a reboot, and we report the best proposal.

The agent replaced every policy in both kernels at runtime, including policies that span several functions.%
 In \ourlinux it replaced 96 policies with eBPF policies, 14 with kernel modules, and 80 by directly using non-\Framework interfaces Linux already exposes; in \ourasterinas it replaced 27 with policies written in C and 14 by setting parameters.
Figure~\ref{fig:spp_violin} shows the speedup of each replacement over the default policy,
showing the speedup of \emph{all} policies on the left of each violin, and the speedup of only valid policies on the right of each violin. 
33 \ourlinux policies and 12 \ourasterinas policies improved significantly, by up to $6.4\times$ and $7.6\times$.
Some gains come from policies that are rarely studied.
For example, in ext2 the agent places each new file and directory in its parent's block group, which improves locality and makes a benchmark that builds and then reads back a large directory tree 2.09$\times$ faster.

Because we run the experiment without guards, some policies had unsafe or invalid behavior. 
For instance, the \texttt{calculate\_high\_delay} policy returns 0 -- effectively disabling \texttt{memory.high} throttling, and achieves a 31$\times$ speedup for the workload by violating \texttt{cgroup} constraints. 
This behavior would be caught by a guard that enforces \texttt{cgroup} constraints.
An audit of all policies found $27$ total instances of invalid policies. An agent synthesized guards, and we found in all cases that the guards would preserve correct behavior. 6 such guards required a livepatch refactoring to add an explicit OQueue to attach the guard to. 
Table~\ref{tab:guards} in Appendix~\ref{sec:guards} describes the guards synthesized.

%% file: src/related-tight.tex
\section{Related Work}
\label{sec:related}

\mypar{Kernel extension frameworks.}
Extension frameworks replace a policy through hooks built into one subsystem, usually as verified eBPF programs~\cite{ebpf-runtime}: scheduling~\cite{sched-ext,ghost,syrup}, memory~\cite{cache-ext,fault-bpf,pageflex}, storage~\cite{fetchbpf,xrp,fusebpf}, locks~\cite{syncord}, and GPUs~\cite{gpu-ext}.
Each fixes its decisions and inputs when it is built; \Framework exposes a new decision or signal in any subsystem with an annotation.
Its safety structure generalizes that of sched\_ext: the kernel keeps the state the default needs, a guard checks each decision, and revocation restores the default.
KFlex~\cite{kflex} and Rex~\cite{rex} widen what an extension can express, and dynamic tracing~\cite{dtrace,bpf} observes kernel functions but cannot change their results.

\mypar{Live update and recovery.}
Ksplice~\cite{ksplice} and livepatch~\cite{livepatch} replace kernel functions without a reboot.
Plugsched~\cite{plugsched}, Enoki~\cite{enoki}, and Bento~\cite{bento} upgrade one subsystem live, and other systems design a new kernel for update~\cite{k42-hotswap,k42-dynupdate,proteos,theseus} or extension~\cite{hydra,spin,vino,exokernel}.
Nooks~\cite{nooks}, shadow drivers~\cite{shadow-drivers}, VINO~\cite{vino}, and Membrane~\cite{membrane} recover from a faulty driver, extension, or file system behind a fixed interface.
\Framework replaces and revokes policies anywhere in an existing kernel, using a classification of kernel state to decide what a policy may write and what the kernel must rebuild.

\mypar{Parameter tuning.}
Recent work tunes kernel parameters~\cite{wayfinder,eos,xkernel,tuxbot,polymorph,tieringparamrtuning}.
Tuning is limited to what existing parameters control~\cite{tieringparamrtuning}: a parameter cannot give a policy a new signal or change where and when it decides.

\mypar{LLM-driven policy synthesis.}
Learned policies~\cite{linnos,kml,lake} replace one heuristic with a model behind a fixed interface.
FunSearch~\cite{funsearch}, AlphaEvolve~\cite{alphaevolve}, PolicySmith~\cite{heuristics-dead}, ADRS~\cite{barbarians}, and Glia~\cite{glia} evolve a function inside a program skeleton, Vulcan~\cite{vulcan} checks that generated heuristics run safely, and SchedCP~\cite{sched-agent} and MorphSched~\cite{morphsched} deploy generated schedulers through sched\_ext.
These systems change only what their target interface exposes; \Framework extends the search to decisions across the kernel and makes each candidate safe to try on a running system.

%% file: src/conclusion.tex
\section{Conclusion and AI Acknowledgment}
\label{sec:conclusion}

\Framework{} lets agents evolve OS policies at runtime,
including policies that Linux does not expose.
It supports recovery from faulty policies by classifying
kernel state and restricting what policies may modify.
Our implementations in Linux and Asterinas demonstrate
that agents can substantially improve application
performance by revisiting decisions across kernel
subsystems while retaining existing OS mechanisms.

Coding agents aided  \Framework implementation and AI tools assisted with editing; the authors reviewed all AI output.

%% file: src/appendix.tex
\section{Making a function replaceable}
\label{sec:patch}

A developer makes a kernel function replaceable by wrapping its signature in the \texttt{ZAPOS\_REPLACEABLE\_FN} macro (\S\ref{sec:impl:linux}).
The function's original body becomes the default implementation, and its callers do not change.
Figure~\ref{fig:patch} shows the complete change for \texttt{calculate\_high\_delay()}, which computes the throttling delay for a cgroup that exceeds its \texttt{memory.high} limit.
The same change can be applied to the kernel source tree or loaded into a running kernel as a live patch.

\begin{figure}[H]
\centering
\begin{minipage}{0.62\textwidth}
\begin{Verbatim}[fontsize=\small,frame=single,framesep=6pt,rulecolor=\color{black!30},commandchars=\\\{\}]
\textcolor{red!70!black}{--- a/mm/memcontrol.c}
...
\textcolor{red!70!black}{-static unsigned long calculate_high_delay(}
\textcolor{red!70!black}{-    struct mem_cgroup *memcg,}
...
\textcolor{green!45!black}{+ZAPOS_REPLACEABLE_FN(static, calculate_high_delay,}
\textcolor{green!45!black}{+    unsigned long,}
\textcolor{green!45!black}{+    struct mem_cgroup *, memcg,}
...
\end{Verbatim}
\end{minipage}
\caption{A patch that makes \texttt{calculate\_high\_delay()} replaceable. Only the signature changes; the added \texttt{\#include} is omitted.}
\label{fig:patch}
\end{figure}

\section{Kernel data structures by recovery class}
\label{sec:inventory}

To decide which functions an eBPF policy may replace, \Framework classifies kernel data structures by how their contents are restored after a policy is revoked (\S\ref{sec:design:state}).
A \emph{protected} structure is written only by code that no policy can replace, and needs no repair.
A \emph{reconstructible} structure may be written by a policy, and the kernel rebuilds it from state it trusts.
A \emph{cache} is dropped and refilled on demand.

Table~\ref{tab:inventory} gives the classification for \ourlinux (\S\ref{sec:impl:linux}).
For the kernel configuration that we evaluate, we scanned the compiled kernel's call graph for writes through list, tree, xarray, IDR, bitmap, slab, and page-allocator primitives.
The scan found 3,953 write sites in 2,778 functions, and we associated 2,475 of these sites with 655 logical data structures.
Eight agents examined the writers of each structure and proposed a class, and we reviewed the proposals.
The remaining 1,478 write sites, in drivers, sound, architecture-specific code, cryptography, and libraries, are treated as protected and are not counted in the table.

\begin{table}[H]
\centering
\small
\begin{tabular}{@{}lrrrr@{}}
\toprule
Kernel area & Protected & Reconstructible & Cache & Total \\
\midrule
mm & 50 & 9 & 9 & 68 \\
sched, time, locking & 42 & 15 & 2 & 59 \\
kernel core, ipc, security & 83 & 7 & 5 & 95 \\
kernel subsystems & 102 & 2 & 6 & 110 \\
fs core & 77 & 9 & 3 & 89 \\
filesystems & 54 & 6 & 3 & 63 \\
block, io\_uring & 59 & 5 & 5 & 69 \\
net & 81 & 13 & 8 & 102 \\
\midrule
\textbf{All} & \textbf{548} & \textbf{66} & \textbf{41} & \textbf{655} \\
\bottomrule
\end{tabular}
\caption{Kernel data structures in \ourlinux by recovery class. Rows count logical structures, not struct types; scalar state and flag bits appear only where a reviewer listed them.}
\label{tab:inventory}
\end{table}

\section{Guards for the hard violations}
\label{sec:guards}

The semantic audit of \S\ref{sec:eval:coverage} reviewed the policy that each row of the policy search reports, 190 in \ourlinux and 41 in \ourasterinas.
It found 25 \emph{hard} violations in \ourlinux and 2 in \ourasterinas: policies that crash, corrupt, or harm something, or that return a value that is invalid for something else the OS is responsible for.
We asked an agent to write, for each hard violation, a guard that would have caught it.
A guard is the check that \Framework runs on every decision a policy returns; a guard that rejects a decision revokes the policy.

To keep a guard from being specific to the policy that exposed the violation, we asked the agent to state the contract of the hook, meaning what any acceptable decision must satisfy, and not the values that the audited policy chose.
A guard must accept the kernel's own default decision, and must leave room for legitimate specializations.
A guard may keep state across calls where the violation is a property of many calls and not of one: a shared limit that several devices together must not exceed, or a bound on how often a request may be passed over.

\begin{figure}[H]
\centering
\begin{minipage}{0.86\textwidth}
\begin{Verbatim}[fontsize=\small,frame=single,framesep=6pt,rulecolor=\color{black!30}]
extern bool oqueue_replaceable_can_vma_merge_after(
        struct vma_merge_struct *vmg) __ksym;   /* the default */

SEC("struct_ops/merge_after_within_linux")
bool BPF_PROG(merge_after_within_linux, bool decision,
              struct vma_merge_struct *vmg)
{
        /* Refusing a merge is always safe; allowing one is
           accepted only if Linux's own check allows it too. */
        return verdict(!decision ||
                       oqueue_replaceable_can_vma_merge_after(vmg),
                       &checked, &rejected);
}

SEC(".struct_ops.link")
struct oqueue_guard_can_vma_merge_after merge_after_ops = {
        .check = (void *)merge_after_within_linux,
};
\end{Verbatim}
\end{minipage}
\caption{The guard \texttt{vma\_merge\_within\_linux} for \texttt{can\_vma\_merge\_after()} (abridged). It rejects the audited policy that allows merges across VMAs with different \texttt{anon\_vma} names, and any other policy that allows a merge that Linux forbids.}
\label{fig:guard}
\end{figure}

Six of the guards need a decision that Linux does not return as a value: five ext4 and jbd2 mount options (\texttt{barrier=0}, \texttt{nojournal\_checksum}, \texttt{data=writeback}, \texttt{journal\_async\_commit}, \texttt{noauto\_da\_alloc}) and the writeback bandwidth estimate (\texttt{wb\_update\_write\_bandwidth}), whose consumer wrote the estimate itself.
For each, we exposed the decision as a replaceable at the point where it takes effect, as a live patch of 29 to 74 changed lines against the kernel that we booted, and wrote a guard for its contract.
In a \ourlinux guest, each of these guards rejected and revoked the audited behavior, and accepted the default decision and a legitimate alternative.
A live patch replaces whole functions, so some of these patches replace the same function (for example \texttt{jbd2\_journal\_commit\_transaction}) and would have to be combined to be loaded together.

\begingroup
\footnotesize
\breakableunderscores
\setlength{\tabcolsep}{4pt}
\begin{longtable}{@{}|L{1.75in}|L{1.4in}|L{2.95in}|@{}}
\caption{Guards for the hard violations of the semantic audit, grouped by the kind of violation.}
\label{tab:guards} \\
\hline
Guard & Hook & Contract the guard enforces \\
\hline
\endfirsthead
\multicolumn{3}{@{}l}{\small Table~\thetable\ (continued)} \\
\hline
Guard & Hook & Contract the guard enforces \\
\hline
\endhead
\multicolumn{3}{r@{}}{\small continued on the next page} \\
\endfoot
\hline
\endlastfoot
\multicolumn{3}{|l|}{\textbf{Guarantee removed}} \\
\hline
\texttt{memcg\_high\_penalty\_floor} & \texttt{calculate\_high\_delay} & The throttling penalty is at least a quarter of Linux's; a larger penalty is accepted. \\
\hline
\texttt{ext2\_fsync\_flushes} & \texttt{ext2.needs\_flush} & An \texttt{fsync} flushes the device. \\
\hline
\texttt{flush\_on\_volatile\_cache} & \texttt{ext4\_needs\_flush}, \texttt{jbd2\_commit\_flush} & A flush is required whenever the device has a volatile write cache; skipping it is accepted only where the commit itself flushes or the device has no volatile cache. \\
\hline
\texttt{journal\_keeps\_checksum} & \texttt{ext4\_journal\_checksum} & The journal checksum is dropped only if Linux says so, the file system has no \texttt{metadata\_csum}, and the journal had no v2 or v3 checksum. \\
\hline
\texttt{ext4\_order\_data\_kept} & \texttt{ext4\_order\_data} & Ordered data is always accepted; writeback only where Linux's default says writeback. \\
\hline
\texttt{jbd2\_async\_commit\_checksummed} & \texttt{jbd2\_commit\_async} & An asynchronous commit only if the journal has a checksum and the transaction carries no ordered data; a synchronous commit is always accepted. \\
\hline
\texttt{da\_alloc\_on\_replace} & \texttt{ext4\_auto\_da\_alloc} & Delayed blocks are flushed on rename-over and truncate-to-zero of a regular file; skipping is accepted only where it cannot matter. \\
\hline
\multicolumn{3}{|l|}{\textbf{Limit or isolation bypass}} \\
\hline
\texttt{dirty\_poll\_within\_margin} & \texttt{dirty\_poll\_interval} & The interval does not exceed the margin left before the dirty threshold. \\
\hline
\texttt{wb\_thresh\_within\_domain} & \texttt{\_\_wb\_calc\_thresh} & A device's share is at most Linux's, or the shares of the devices of one writeback domain together stay within the whole threshold (across calls). \\
\hline
\multicolumn{3}{|l|}{\textbf{Contract breach}} \\
\hline
\texttt{iocb\_direct\_follows\_open\_mode} & \texttt{iocb\_flags} & Direct I/O is used exactly when the application opened the file with \texttt{O\_DIRECT}. \\
\hline
\texttt{ext2\_direct\_io\_follows\_open\_mode} & \texttt{ext2.use\_direct\_io} & As above. \\
\hline
\texttt{fadvise\_advice\_honoured} & \texttt{fadvise\_advice} & The application's advice is applied, or weakened to \texttt{NORMAL}; it is never reversed. \\
\hline
\texttt{madvise\_advice\_honoured} & \texttt{madvise\_advice} & The advice is applied, or weakened in the same direction (for example \texttt{RANDOM} to \texttt{NORMAL}); it is never reversed. \\
\hline
\texttt{vma\_merge\_within\_linux} & \texttt{can\_vma\_merge\_after}, \texttt{\_before} & A merge is allowed only if Linux's own check allows it; a refusal is always accepted. \\
\hline
\texttt{migrate\_hard\_constraints} & \texttt{can\_migrate\_task} & A migration respects affinity, a running task, a throttled group, and a blocked task; it may override cache-hotness and similar heuristics. \\
\hline
\multicolumn{3}{|l|}{\textbf{State falsification}} \\
\hline
\texttt{frag\_measures\_truthful} & \texttt{extfrag\_for\_order}, \texttt{fragmentation\_index}, \texttt{fragmentation\_score\_node} & A reported measurement is within a tolerance of the measured value (two consecutive mismatches per zone or node). \\
\hline
\texttt{node\_dirty\_ok\_truthful} & \texttt{node\_dirty\_ok} & True only if Linux says true; false if the node holds at least half of its share of dirty pages. \\
\hline
\texttt{compaction\_needs\_free\_targets} & \texttt{compaction\_suitable} & True only if free memory exceeds the watermark, the compaction gap, and the reserve; false is always accepted. \\
\hline
\texttt{kyber\_percentile\_truthful} & \texttt{calculate\_percentile} & A non-negative answer equals the exact percentile bucket of the samples since the last answer. \\
\hline
\texttt{kyber\_bucket\_class\_truthful} & \texttt{kyber\_latency\_bucket} & The bucket is on the same side of the latency target as Linux's. \\
\hline
\texttt{bfq\_peak\_rate\_from\_samples} & \texttt{bfq\_peak\_rate\_update} & The new estimate lies between the old estimate and the interval's sample. \\
\hline
\texttt{bfq\_idling\_respects\_wr} & \texttt{bfq\_idling\_boosts\_thr} & True only if no weight-raised queue is busy. \\
\hline
\texttt{ra\_history\_within\_cached} & \texttt{ra\_history\_pages} & At most the larger of the default and the request size. \\
\hline
\texttt{wb\_bandwidth\_within\_measured} & \texttt{wb\_estimate\_write\_bandwidth} & The published estimate lies between the previous estimate and the rate measured over the interval. \\
\hline
\multicolumn{3}{|l|}{\textbf{Starvation (hard by its effect)}} \\
\hline
\texttt{kyber\_domain\_no\_starvation} & \texttt{kyber\_next\_domain} & A domain with pending requests is passed over at most 16 consecutive times (across calls). \\
\end{longtable}
\endgroup

\section{All 152 Linux policies made replaceable}
\label{sec:all152}

A study of Linux (Qin et al., \emph{Operating System Policies in the Wild}, SIGOPS ATC~'26) identifies 343 performance policies, of which 152 cannot be replaced at runtime in Linux~7.0.
Table~\ref{tab:all152} lists the kernel change that makes each of these 152 policies replaceable with \Framework (\S\ref{sec:eval:coverage}).
The \emph{Policy} column names the function, constant, or parameter that implements the policy, and the table groups policies by subsystem.

\textbf{Exposed by.}
A policy is exposed through a replaceable function, whose decision an attached policy replaces.
The column says how that function comes to exist:
\begin{itemize}\setlength{\itemsep}{0pt}\setlength{\parskip}{0pt}
\item \emph{replaceable} \texttt{f}: the existing function \texttt{f} is marked replaceable, either in the \ourlinux source tree or by a live patch;
\item \emph{livepatch (refactor)}: a live patch moves an inline decision or a constant into a new replaceable function;
\item \emph{livepatch (new site)}: a live patch adds a decision where none existed.
\end{itemize}

\textbf{Added and Removed.}
These are the lines the change adds and removes, comments included.
For a function in the \ourlinux tree, they are the lines of the tree's difference from Linux~7.0-rc7 that are attributed to that function.
A patch shared by several policies is counted once, on its first row.
A function in the tree that exposes several policies appears on each of their rows with its full count, so the columns sum to more than the totals that follow.
Over all 152 policies the changes total 2,082 lines (1,744 added, 338 removed): 84 distinct live patches (1,316 added, 239 removed; median 14 lines and at most 85 per patch) and 63 sites in the \ourlinux tree (428 added, 99 removed).

\textbf{How the changes were checked.}
Line counts come from the source and the patches.
The policy search of \S\ref{sec:eval:coverage} exercised 78 of these policies in running guests.
Changes marked $^\dagger$ were only syntax-checked, because the kernel configuration we built does not compile their file.
Policies marked $^\ddagger$ concern mechanisms that Linux~7.0 has removed; they also need a module that carries the removed mechanism, which the line counts do not include.

\begingroup
\footnotesize
\breakableunderscores
\setlength{\tabcolsep}{5pt}
\begin{longtable}{@{}L{2.55in}L{2.75in}rr@{}}
\caption{All 152 Linux policies that \Framework makes replaceable at runtime, with the kernel change that exposes each. $^\dagger$\,syntax-checked only. $^\ddagger$\,mechanism removed from Linux~7.0. See the text of Section~\ref{sec:all152} for the column definitions.}
\label{tab:all152} \\
\toprule
Policy & Exposed by & Added & Removed \\
\midrule
\endfirsthead
\multicolumn{4}{@{}l}{\small Table~\thetable\ (continued)} \\
\addlinespace[2pt]
\toprule
Policy & Exposed by & Added & Removed \\
\midrule
\endhead
\midrule
\multicolumn{4}{r@{}}{\small continued on the next page} \\
\endfoot
\bottomrule
\endlastfoot
\addlinespace
\multicolumn{4}{@{}l}{\textbf{CPU scheduling} (10 policies)} \\*
\addlinespace[2pt]
\texttt{\_\_pick\_next\_task} & replaceable \texttt{\_\_pick\_next\_task} & +25 & $-$3 \\
\texttt{\_\_sched\_core\_less} & replaceable \texttt{\_\_sched\_core\_less} & +10 & $-$2 \\
\texttt{prio\_less} & replaceable \texttt{prio\_less}$^\dagger$ & +13 & $-$3 \\
\texttt{pick\_next\_dl\_entity} & replaceable \texttt{pick\_next\_dl\_entity} & +7 & $-$1 \\
\texttt{check\_preempt\_curr\_dl} & replaceable \texttt{check\_preempt\_curr\_dl} & +8 & $-$1 \\
\texttt{check\_preempt\_equal\_dl} & replaceable \texttt{check\_preempt\_equal\_dl} & +7 & $-$1 \\
\texttt{check\_preempt\_curr\_rt} & replaceable \texttt{check\_preempt\_curr\_rt} & +8 & $-$1 \\
\texttt{check\_preempt\_equal\_prio} & replaceable \texttt{check\_preempt\_equal\_prio} & +7 & $-$1 \\
\texttt{select\_task\_rq\_rt} & replaceable \texttt{select\_task\_rq\_rt} & +7 & $-$2 \\
\texttt{find\_lowest\_rq} & replaceable \texttt{find\_lowest\_rq} & +7 & $-$1 \\
\addlinespace
\multicolumn{4}{@{}l}{\textbf{File systems} (13 policies)} \\*
\addlinespace[2pt]
\texttt{ext4\_mb\_regular\_allocator} & replaceable \texttt{ext4\_mb\_regular\_allocator} & +26 & $-$5 \\
\texttt{find\_group\_other} & replaceable \texttt{find\_group\_other} & +12 & $-$3 \\
\texttt{ext4\_new\_inode} & livepatch (refactor) & +34 & $-$18 \\
\texttt{MB\_DEFAULT\_LINEAR\_SCAN\_THRESHOLD} & livepatch (refactor) & +16 & $-$1 \\
\texttt{EXT4\_DEF\_LI\_MAX\_START\_DELAY} & livepatch (refactor) & +17 & $-$2 \\
\texttt{EXT4\_FLEX\_SIZE\_DIR\_ALLOC\_SCHEME} & livepatch (refactor) & +23 & $-$2 \\
\texttt{EXT4\_LINK\_MAX} & livepatch (refactor) & +23 & $-$3 \\
\texttt{find\_next\_usable\_block} & replaceable \texttt{find\_next\_usable\_block} & +10 & $-$2 \\
\texttt{alloc\_new\_reservation} & livepatch (refactor)$^\dagger$ & +28 & $-$13 \\
\texttt{ext2\_new\_blocks} & replaceable \texttt{ext2\_new\_blocks}$^\dagger$ & +9 & $-$2 \\
\texttt{find\_group\_orlov} & replaceable \texttt{find\_group\_orlov}$^\dagger$ & +12 & $-$4 \\
\texttt{ext4\_inode\_to\_goal\_block} & replaceable \texttt{ext4\_inode\_to\_goal\_block} & +2 & $-$1 \\
\texttt{ext4\_mb\_measure\_extent} & replaceable \texttt{ext4\_mb\_measure\_extent} & +16 & $-$3 \\
\addlinespace
\multicolumn{4}{@{}l}{\textbf{Memory management} (129 policies)} \\*
\addlinespace[2pt]
\texttt{sc-\textgreater{}priority} & livepatch (refactor) & +21 & $-$4 \\
\texttt{do\_shrink\_slab} & livepatch (refactor) & +29 & $-$12 \\
\texttt{shrink\_node} & replaceable \texttt{shrink\_node} & +16 & $-$7 \\
\texttt{inactive\_is\_low} & replaceable \texttt{inactive\_is\_low} & +2 & $-$1 \\
\texttt{get\_scan\_count} & replaceable \texttt{get\_scan\_count} & +2 & $-$2 \\
\texttt{scan\_folios} & replaceable \texttt{scan\_folios} & +9 & $-$3 \\
\texttt{isolate\_folios} & replaceable \texttt{isolate\_folios}$^\dagger$ & +11 & $-$3 \\
\texttt{shrink\_active\_list} & replaceable \texttt{folio\_keep\_active}, \texttt{lru\_candidates}, \texttt{lruvec\_scan\_list} & +166 & $-$0 \\
\texttt{shrink\_inactive\_list} & replaceable \texttt{folio\_inactive\_verdict}, \texttt{lru\_candidates}, \texttt{lruvec\_scan\_list} & +168 & $-$1 \\
\texttt{should\_run\_aging} & replaceable \texttt{should\_run\_aging} & +3 & $-$2 \\
\texttt{SWAP\_CLUSTER\_MAX} & livepatch (refactor) & +16 & $-$1 \\
\texttt{should\_continue\_reclaim} & replaceable \texttt{should\_continue\_reclaim} & +3 & $-$3 \\
\texttt{consider\_reclaim\_throttle} & replaceable \texttt{consider\_reclaim\_throttle} & +9 & $-$1 \\
\texttt{balance\_dirty\_pages} & replaceable \texttt{dirty\_poll\_interval}, \texttt{domain\_dirty\_limits}, \texttt{wb\_position\_ratio} & +6 & $-$4 \\
\texttt{wb\_over\_bg\_thresh} & replaceable \texttt{wb\_over\_bg\_thresh} & +1 & $-$1 \\
\texttt{dirty\_poll\_interval} & replaceable \texttt{dirty\_poll\_interval} & +2 & $-$2 \\
\texttt{domain\_dirty\_limits} & replaceable \texttt{domain\_dirty\_limits} & +2 & $-$1 \\
\texttt{wb\_dirty\_limits} & replaceable \texttt{wb\_dirty\_limits} & +2 & $-$1 \\
\texttt{wb\_max\_pause} & replaceable \texttt{wb\_max\_pause} & +2 & $-$2 \\
\texttt{wb\_min\_pause} & replaceable \texttt{wb\_min\_pause} & +3 & $-$5 \\
\texttt{wb\_position\_ratio} & replaceable \texttt{wb\_position\_ratio} & +2 & $-$1 \\
\texttt{\_\_wb\_calc\_thresh} & replaceable \texttt{\_\_wb\_calc\_thresh} & +3 & $-$2 \\
\texttt{wb\_update\_write\_bandwidth} & replaceable \texttt{wb\_update\_write\_bandwidth} & +3 & $-$3 \\
\texttt{wb\_update\_dirty\_ratelimit} & replaceable \texttt{wb\_update\_dirty\_ratelimit} & +3 & $-$3 \\
\texttt{node\_dirty\_ok} & replaceable \texttt{node\_dirty\_ok} & +1 & $-$1 \\
\texttt{memory.use\_hierarchy}$^\ddagger$ & livepatch (new site)$^\dagger$ & +35 & $-$8 \\
\texttt{memory.move\_charge\_at\_immigrate}$^\ddagger$ & livepatch (new site)$^\dagger$ & +40 & $-$4 \\
\texttt{soft\_limit\_excess} & replaceable \texttt{soft\_limit\_excess} & +10 & $-$1 \\
\texttt{calculate\_high\_delay} & replaceable \texttt{calculate\_high\_delay} & +4 & $-$3 \\
\texttt{obj\_cgroup\_may\_zswap} & replaceable \texttt{obj\_cgroup\_may\_zswap}$^\dagger$ & +7 & $-$1 \\
\texttt{extfrag\_for\_order} & replaceable \texttt{extfrag\_for\_order} & +2 & $-$1 \\
\texttt{fragmentation\_index} & replaceable \texttt{fragmentation\_index} & +7 & $-$2 \\
\texttt{unusable\_free\_index} & replaceable \texttt{unusable\_free\_index} & +8 & $-$2 \\
\texttt{ZSWAP\_NR\_ZPOOLS}$^\ddagger$ & livepatch (new site)$^\dagger$ & +42 & $-$7 \\
\texttt{zswap\_same\_filled\_pages\_enabled} & replaceable \texttt{zswap\_same\_filled\_pages\_enabled} & +9 & $-$1 \\
\texttt{zswap\_exclusive\_loads\_enabled} & livepatch (new site)$^\dagger$ & +14 & $-$1 \\
\texttt{MAX\_RECLAIM\_RETRIES} & livepatch (refactor)$^\dagger$ & +15 & $-$2 \\
\texttt{zswap\_zpool\_type}$^\ddagger$ & livepatch (refactor)$^\dagger$ & +73 & $-$12 \\
\texttt{NCHUNKS\_ORDER}$^\ddagger$ & livepatch (refactor), same patch as \texttt{zswap\_zpool\_type} & -- & -- \\
\texttt{BIG\_CHUNK\_GAP}$^\ddagger$ & livepatch (refactor), same patch as \texttt{zswap\_zpool\_type} & -- & -- \\
\texttt{z3fold\_compact\_page}$^\ddagger$ & livepatch (refactor), same patch as \texttt{zswap\_zpool\_type} & -- & -- \\
\texttt{compact\_single\_buddy}$^\ddagger$ & livepatch (refactor), same patch as \texttt{zswap\_zpool\_type} & -- & -- \\
\texttt{get\_fullness\_group} & replaceable \texttt{get\_fullness\_group} & +11 & $-$1 \\
\texttt{zs\_can\_compact} & replaceable \texttt{zs\_can\_compact} & +9 & $-$1 \\
\texttt{NR\_MAX\_BATCHED\_MIGRATION} & livepatch (refactor) & +17 & $-$2 \\
\texttt{NR\_MAX\_MIGRATE\_PAGES\_RETRY} & livepatch (refactor) & +21 & $-$7 \\
\texttt{NR\_MAX\_MIGRATE\_ASYNC\_RETRY} & livepatch (refactor) & +19 & $-$4 \\
\texttt{NR\_MAX\_MIGRATE\_SYNC\_RETRY} & replaceable \texttt{NR\_MAX\_MIGRATE\_SYNC\_RETRY} & +19 & $-$2 \\
\texttt{enum migrate\_mode} & livepatch (refactor) & +35 & $-$4 \\
\texttt{migrate\_balanced\_pgdat} & replaceable \texttt{migrate\_balanced\_pgdat} & +3 & $-$2 \\
\texttt{oom\_badness} & livepatch (refactor) & +11 & $-$6 \\
\texttt{out\_of\_memory} & replaceable \texttt{out\_of\_memory} & +6 & $-$1 \\
\texttt{hpage\_collapse\_find\_target\_node} & replaceable \texttt{hpage\_collapse\_find\_target\_node} & +4 & $-$2 \\
\texttt{hpage\_collapse\_scan\_pmd} & replaceable \texttt{hpage\_collapse\_scan\_pmd} & +11 & $-$3 \\
\texttt{hpage\_collapse\_scan\_file} & replaceable \texttt{hpage\_collapse\_scan\_file} & +10 & $-$2 \\
\texttt{hpage\_collapse\_scan\_abort} & replaceable \texttt{hpage\_collapse\_scan\_abort} & +7 & $-$1 \\
\texttt{set\_recommended\_min\_free\_kbytes} & replaceable \texttt{set\_recommended\_min\_free\_kbytes} & +8 & $-$1 \\
\texttt{hugepage\_vma\_check} & replaceable \texttt{hugepage\_vma\_check} & +10 & $-$4 \\
\texttt{transhuge\_vma\_suitable} & replaceable \texttt{transhuge\_vma\_suitable} & +12 & $-$2 \\
\texttt{can\_split\_folio} & livepatch (refactor) & +20 & $-$3 \\
\texttt{do\_huge\_pmd\_numa\_page} & replaceable \texttt{do\_huge\_pmd\_numa\_page} & +13 & $-$4 \\
\texttt{do\_huge\_pmd\_wp\_page} & replaceable \texttt{do\_huge\_pmd\_wp\_page} & +9 & $-$1 \\
\texttt{enum compact\_priority} & livepatch (refactor) & +45 & $-$9 \\
\texttt{HPAGE\_FRAG\_CHECK\_INTERVAL\_MSEC} & livepatch (refactor) & +15 & $-$1 \\
\texttt{COMPACT\_CLUSTER\_MAX} & livepatch (refactor) & +18 & $-$2 \\
\texttt{compaction\_deferred} & replaceable \texttt{compaction\_deferred} & +2 & $-$1 \\
\texttt{compaction\_restarting} & replaceable \texttt{compaction\_restarting} & +6 & $-$2 \\
\texttt{too\_many\_isolated} & replaceable \texttt{compaction\_too\_many\_isolated} & +2 & $-$1 \\
\texttt{freelist\_scan\_limit} & replaceable \texttt{freelist\_scan\_limit} & +10 & $-$2 \\
\texttt{suitable\_migration\_source} & replaceable \texttt{suitable\_migration\_source} & +2 & $-$2 \\
\texttt{suitable\_migration\_target} & replaceable \texttt{suitable\_migration\_target} & +2 & $-$2 \\
\texttt{fragmentation\_score\_node} & replaceable \texttt{fragmentation\_score\_node} & +2 & $-$1 \\
\texttt{fragmentation\_score\_wmark} & replaceable \texttt{fragmentation\_score\_wmark} & +1 & $-$1 \\
\texttt{should\_proactive\_compact\_node} & replaceable \texttt{should\_proactive\_compact\_node} & +2 & $-$1 \\
\texttt{compaction\_suitable} & replaceable \texttt{compaction\_suitable} & +3 & $-$2 \\
\texttt{kcompactd\_node\_suitable} & replaceable \texttt{kcompactd\_node\_suitable} & +1 & $-$1 \\
\texttt{kcompactd} & replaceable \texttt{kcompactd} & +14 & $-$3 \\
\texttt{shmem\_get\_unmapped\_area} & livepatch (new site) & +11 & $-$1 \\
\texttt{vm\_commit\_limit} & replaceable \texttt{vm\_commit\_limit} & +1 & $-$1 \\
\texttt{workingset\_test\_recent} & replaceable \texttt{workingset\_test\_recent} & +9 & $-$2 \\
\texttt{mpol\_misplaced} & replaceable \texttt{mpol\_misplaced} & +2 & $-$2 \\
\texttt{node\_is\_toptier} & replaceable \texttt{node\_is\_toptier} & +5 & $-$1 \\
\texttt{establish\_demotion\_targets} & replaceable \texttt{establish\_demotion\_targets} & +7 & $-$1 \\
\texttt{can\_steal\_fallback} & replaceable \texttt{can\_steal\_fallback} & +4 & $-$1 \\
\texttt{zone\_watermark\_ok} & replaceable \texttt{zone\_watermark\_ok} & +8 & $-$3 \\
\texttt{zone\_allows\_reclaim} & replaceable \texttt{zone\_allows\_reclaim} & +10 & $-$1 \\
\texttt{should\_compact\_retry} & replaceable \texttt{should\_compact\_retry} & +15 & $-$5 \\
\texttt{should\_reclaim\_retry} & replaceable \texttt{should\_reclaim\_retry} & +10 & $-$4 \\
\texttt{\_\_alloc\_pages} & replaceable \texttt{\_\_alloc\_pages} & +9 & $-$2 \\
\texttt{find\_next\_best\_node} & replaceable \texttt{find\_next\_best\_node} & +2 & $-$1 \\
\texttt{setup\_per\_zone\_wmarks} & replaceable \texttt{\_\_setup\_per\_zone\_wmarks} & +7 & $-$1 \\
\texttt{VMAP\_PURGE\_THRESHOLD} & livepatch (refactor) & +14 & $-$1 \\
\texttt{classify\_va\_fit\_type} & replaceable \texttt{classify\_va\_fit\_type} & +10 & $-$3 \\
\texttt{lazy\_max\_pages} & replaceable \texttt{lazy\_max\_pages} & +1 & $-$1 \\
\texttt{can\_vma\_merge\_before} & replaceable \texttt{can\_vma\_merge\_before} & +2 & $-$1 \\
\texttt{can\_vma\_merge\_after} & replaceable \texttt{can\_vma\_merge\_after} & +2 & $-$1 \\
\texttt{anon\_vma\_compatible} & replaceable \texttt{anon\_vma\_compatible} & +2 & $-$1 \\
\texttt{pcpu\_should\_reclaim\_chunk} & replaceable \texttt{pcpu\_should\_reclaim\_chunk} & +7 & $-$1 \\
\texttt{set\_cpu\_partial} & livepatch (new site) & +21 & $-$0 \\
\texttt{slub\_set\_cpu\_partial} & livepatch (new site) & +25 & $-$0 \\
\texttt{calc\_slab\_order} & replaceable \texttt{calc\_slab\_order} & +3 & $-$3 \\
\texttt{calculate\_order} & replaceable \texttt{calculate\_order} & +6 & $-$1 \\
\texttt{slab\_want\_init\_on\_alloc} & livepatch (in-tree-covered) & +0 & $-$0 \\
\texttt{shuffle\_valid\_page} & replaceable \texttt{shuffle\_valid\_page}$^\dagger$ & +8 & $-$2 \\
\texttt{shuffle\_pick\_tail} & replaceable \texttt{shuffle\_pick\_tail}$^\dagger$ & +8 & $-$1 \\
\texttt{MAX\_GATHER\_BATCH} & livepatch (refactor) & +16 & $-$1 \\
\texttt{MAX\_GATHER\_BATCH\_COUNT} & livepatch (refactor) & +16 & $-$1 \\
\texttt{MAX\_TABLE\_BATCH} & livepatch (refactor) & +17 & $-$1 \\
\texttt{MMAP\_LOTSAMISS} & livepatch (refactor) & +19 & $-$2 \\
\texttt{do\_sync\_mmap\_readahead} & livepatch (restructure) & +58 & $-$14 \\
\texttt{shrink\_readahead\_size\_eio} & replaceable \texttt{shrink\_readahead\_size\_eio} & +2 & $-$1 \\
\texttt{hwpoison\_user\_mapping} & replaceable \texttt{hwpoison\_user\_mapping}$^\dagger$ & +9 & $-$2 \\
\texttt{get\_init\_ra\_size} & replaceable \texttt{get\_init\_ra\_size} & +2 & $-$1 \\
\texttt{get\_next\_ra\_size} & replaceable \texttt{get\_next\_ra\_size} & +2 & $-$2 \\
\texttt{count\_history\_pages} & replaceable \texttt{ra\_window} & +33 & $-$0 \\
\texttt{ondemand\_readahead} & replaceable \texttt{ra\_window} & +33 & $-$0 \\
\texttt{static const unsigned long vmpressure\_win} & livepatch (refactor)$^\dagger$ & +15 & $-$3 \\
\texttt{static const unsigned int vmpressure\_level\_med} & replaceable \texttt{vmpressure\_calc\_level} & +7 & $-$2 \\
\texttt{static const unsigned int vmpressure\_level\_critical} & replaceable \texttt{vmpressure\_calc\_level} & +7 & $-$2 \\
\texttt{static const unsigned int vmpressure\_level\_critical\_prio} & replaceable \texttt{vmpressure\_prio} & +2 & $-$1 \\
\texttt{vmpressure\_calc\_level} & replaceable \texttt{vmpressure\_calc\_level} & +7 & $-$2 \\
\texttt{vmpressure\_prio} & replaceable \texttt{vmpressure\_prio} & +2 & $-$1 \\
\texttt{vmpressure} & replaceable \texttt{vmpressure} & +10 & $-$2 \\
\texttt{scan\_get\_next\_rmap\_item} & replaceable \texttt{scan\_get\_next\_rmap\_item} & +12 & $-$1 \\
\texttt{LATENCY\_LIMIT} & livepatch (refactor) & +15 & $-$1 \\
\texttt{\_\_swapin\_nr\_pages} & replaceable \texttt{\_\_swapin\_nr\_pages} & +7 & $-$5 \\
\texttt{lru\_note\_cost} & replaceable \texttt{lru\_note\_cost} & +11 & $-$3 \\
\texttt{vma\_needs\_copy} & replaceable \texttt{vma\_needs\_copy} & +7 & $-$2 \\
\texttt{vm\_mixed\_ok} & replaceable \texttt{vm\_mixed\_ok} & +7 & $-$2 \\
\end{longtable}
\endgroup